\documentclass[aps,prresearch,onecolumn,groupedaddress,nofootinbib,floatfix]{revtex4-2}

\usepackage{amsmath,amssymb,bm}
\usepackage{graphicx}
\usepackage{xcolor}
\usepackage[hypertexnames=false]{hyperref}
\hypersetup{hidelinks}
\usepackage{booktabs}
\usepackage{siunitx}
\usepackage{longtable}
\usepackage[capitalise]{cleveref}
\usepackage{placeins}

\renewcommand{\thesection}{\arabic{section}}
\renewcommand{\thesubsection}{\thesection.\arabic{subsection}}

\newcommand{\ascore}{\textsc{A-SCORE}}
\newcommand{\ccsd}{\text{CCSD}}
\newcommand{\ccsdt}{\text{CCSD(T)}}
\newcommand{\dmrg}{\text{DMRG}}
\newcommand{\casdmrg}{\text{CAS-DMRG}}

\newcommand{\dft}{\text{DFT}}
\newcommand{\cbs}{\text{CBS}}

\newcommand{\Ha}{\text{Ha}}
\definecolor{darkgreen}{rgb}{0.0, 0.45, 0.0}

\begin{document}

\title{Glutathione Reactivity of Covalent Warheads: Laying the Groundwork for Fault-Tolerant Quantum Computing in Drug Discovery}

\author{Borna~Zandkarimi}
\email{Corresponding Author. Email: bzandkarimi@psiquantum.com}
\author{Christopher~Malbon}
\author{Abhishek~Mitra}
\author{Buu~Pham}
\author{Cristian~Cortes}
\author{Paola~Bisignano}
\author{Arpan~Kundu}
\email{Corresponding Author. Email: akundu@psiquantum.com}
\affiliation{PsiQuantum, 700 Hansen Way, Palo Alto, CA 94304}

\date{\today}

\begin{abstract}
Fault-tolerant quantum computing (FTQC) could improve molecular electronic-structure predictions, but its near-term value for drug discovery requires experimentally grounded targets. We develop a quantum-classical workflow for predicting glutathione (GSH) reactivity of covalent warheads and benchmark activation free energies against measurements for 50 compounds. Density functional theory (DFT) gives a mean absolute error (MAE) of 6.0 kcal/mol and systematically underestimates reaction barriers. Coupled-cluster singles and doubles with complete-basis-set correction (CCSD/CBS) lowers the MAE to 1.9 kcal/mol and gives a Spearman rank correlation of 0.70. For four diverse warheads, density matrix renormalization group (DMRG) calculations extrapolated to infinite bond dimension reveal coupled-cluster correlation-energy errors of up to 7 kcal/mol. Nevertheless, reactant and transition-state errors largely cancel, keeping barrier errors at or below 0.6 kcal/mol across these cases. Thus, accurate barriers alone do not establish that coupled-cluster correlation energies are accurate, and the extent of cancellation cannot be known in advance. We use these results to define an Additive-Subtractive Composite Reaction-Energy (A-SCORE) workflow that combines full-system coupled-cluster energies, complete-basis-set corrections, active-space corrections, and DFT thermal and entropic contributions. The active-space correction maps to quantum phase estimation. Resource estimates for four transition states span 247-1224 logical qubits, depending on the space-time tradeoff; even the largest active space (84 electrons in 59 orbitals) requires 426 logical qubits at maximum batching, suggesting that all targets may fall within the logical-qubit budgets projected for near-term FTQC hardware. These results establish GSH reactivity as an experimentally validated benchmark for FTQC in drug discovery.
\end{abstract}

\maketitle

\section{Introduction}
\label{sec:intro}

Targeted covalent inhibitors have emerged as an important drug modality, offering sustained target engagement, enhanced potency, and differentiated selectivity profiles~\cite{Singh2011,Johnson2010,Baillie2016,Nomura2023}. The reactive electrophilic ``warhead'' must be carefully optimized: too reactive risks off-target modification and toxicity, whereas insufficient reactivity can limit productive covalent target engagement~\cite{Baillie2016}. Glutathione (GSH) reactivity, the half-life of warhead consumption by the tripeptide glutathione, serves as the principal experimental proxy for intrinsic warhead reactivity during lead optimization~\cite{Cee2015,Flanagan2014}.

Computational prediction of GSH reactivity requires accurate reaction barrier heights for the thiol--Michael addition, a deceptively challenging problem. Several groups have made important contributions toward this goal, predominantly using density functional theory (DFT). Cee \textit{et al.}~\cite{Cee2015} measured GSH reaction rates for a systematic series of N-arylacrylamides with varied aryl substituents and showed that Becke three-parameter Lee–Yang–Parr (B3LYP) hybrid density functional with the 6-311+G(d,p) basis set~\cite{Becke1993,Lee1988,Vosko1980,Stephens1994} activation energies and free energies correlate with experimental rates ($R^2 \approx 0.75$--$0.83$), establishing DFT as a viable screening tool for homologous warhead series. Birkholz \textit{et al.}~\cite{Birkholz2020} extended this approach to $\alpha$- and $\beta$-substituted acrylamides, but found that B3LYP transition-state optimizations were frequently unreliable for these substrates, necessitating a switch to the $\omega$B97X-D functional. Even with $\omega$B97X-D, the computational model captured experimental trends only approximately ($R^2 \approx 0.6$--$0.9$ depending on the subset), and the authors noted that explicit solvent interactions may be required for quantitative accuracy across structurally diverse electrophiles. Flanagan \textit{et al.}~\cite{Flanagan2014} provided an early systematic assessment of warhead reactivities across multiple electrophile classes, while Ward \textit{et al.}~\cite{Ward2013} developed structure–reactivity relationships for acrylamides targeting the epidermal growth factor receptor (EGFR), a receptor tyrosine kinase whose dysregulation drives proliferation in multiple solid tumors and is a validated oncology target for covalent inhibitors.

Beyond DFT-based approaches, Palazzesi \textit{et al.}~\cite{Palazzesi2019} proposed using HOMO/LUMO-derived electrophilicity indices as fast reactivity predictors, though this approach shows considerable error for non-terminal acrylamides. Machine learning methods have also been explored: Palazzesi \textit{et al.}~\cite{Palazzesi2020} trained a model (BIreactive) on over 20{,}000 DFT transition states from $\sim$4{,}000 covalent compounds, while Zhang \textit{et al.}~\cite{Zhang2025} recently assembled a curated dataset of 419 cysteine-targeted covalent compounds and developed ensemble fingerprint-based models (FP-Stack) achieving Pearson and Spearman correlations of $\sim$0.80 and $\sim$0.75, respectively. Notably, Zhang \textit{et al.} found that quantum-mechanical electrophilicity indices yielded poor correlations ($R^2 \approx 0.2$) for their structurally diverse dataset, underscoring the limitations of single-descriptor approaches for complex drug-like molecules. Mechanistic studies by Roseli \textit{et al.}~\cite{Roseli2023} have further illuminated the rich landscape of thiol addition pathways.

A common thread across these studies is that computational predictions perform well \textit{within} narrow warhead classes but degrade substantially when applied \textit{across} diverse electrophilic scaffolds. Moreover, all prior work has relied exclusively on DFT or semi-empirical descriptors; no study has systematically evaluated post-Hartree--Fock methods, e.g., coupled cluster (CC) theory, or density matrix renormalization group (DMRG) theory, for GSH barrier prediction across a large, diverse benchmark set. This gap is significant because reaction barriers are highly sensitive to electron correlation, solvation, and electronic structure changes along the reaction coordinate~\cite{Bartlett2007}, effects that DFT captures only approximately.

At the intersection of these challenges, fault-tolerant quantum computing (FTQC) offers the prospect of exact many-body solutions for molecules too large and strongly correlated for classical methods~\cite{Blunt2022,Kivlichan2018,vonBurg2021,Alexeev2025}. Yet a critical disconnect persists: most quantum computing studies start from an algorithm and search for suitable molecules, exemplified by landmark resource estimates for nitrogen fixation~\cite{Reiher2017} and homogeneous catalysis~\cite{vonBurg2021}, rather than starting from a pharmaceutical endpoint~\cite{Santagati2024,Cao2019}. Rather than starting from a quantum algorithm, we start from GSH reactivity as an experimentally measurable property relevant to warhead optimization and compound prioritization, and ask what level of computational accuracy is required to predict it reliably. We then determine where current computational methods meet this requirement and where higher-accuracy electronic structure methods may add value.  Our approach proceeds in three stages:

\begin{enumerate}
  \item \textbf{Classical benchmarking.} We evaluate DFT and coupled cluster methods (CCSD/CBS, CCSD(T)/CBS with complete basis set correction) against experimental GSH reactivities for 50 diverse covalent warheads, establishing that DFT, the current pharma standard, is inadequate, while CCSD/CBS approaches chemical accuracy.
  
  \item \textbf{Diagnostic analysis via DMRG.} Using DMRG calculations on four warheads with active spaces up to [84e,59o] and extrapolated to the infinite bond dimension limit as a near-exact reference, we demonstrate that the absolute energy discrepancy between coupled cluster and the DMRG reference can reach up to 7~kcal/mol for CCSD, yet coupled cluster benefits from favorable error cancellation when computing barrier heights.
  
  \item \textbf{Composite workflow (\ascore{}).} We employ the Additive--Subtractive Composite Reaction Energy scheme, which decomposes the reaction free energy into a coupled cluster baseline, an active-space correction (the natural target for quantum phase estimation on early FTQC hardware), and thermal/entropic contributions from DFT.
\end{enumerate}

This framework identifies precisely where higher-accuracy electronic structure treatment is required and, in turn, where quantum computing may add value, and provides a concrete resource estimation target tied to experimental pharmaceutical outcomes.

\section{Results and Discussion}
\label{sec:results}

\begin{figure}[ht]
  \centering
  \includegraphics[width=\textwidth]{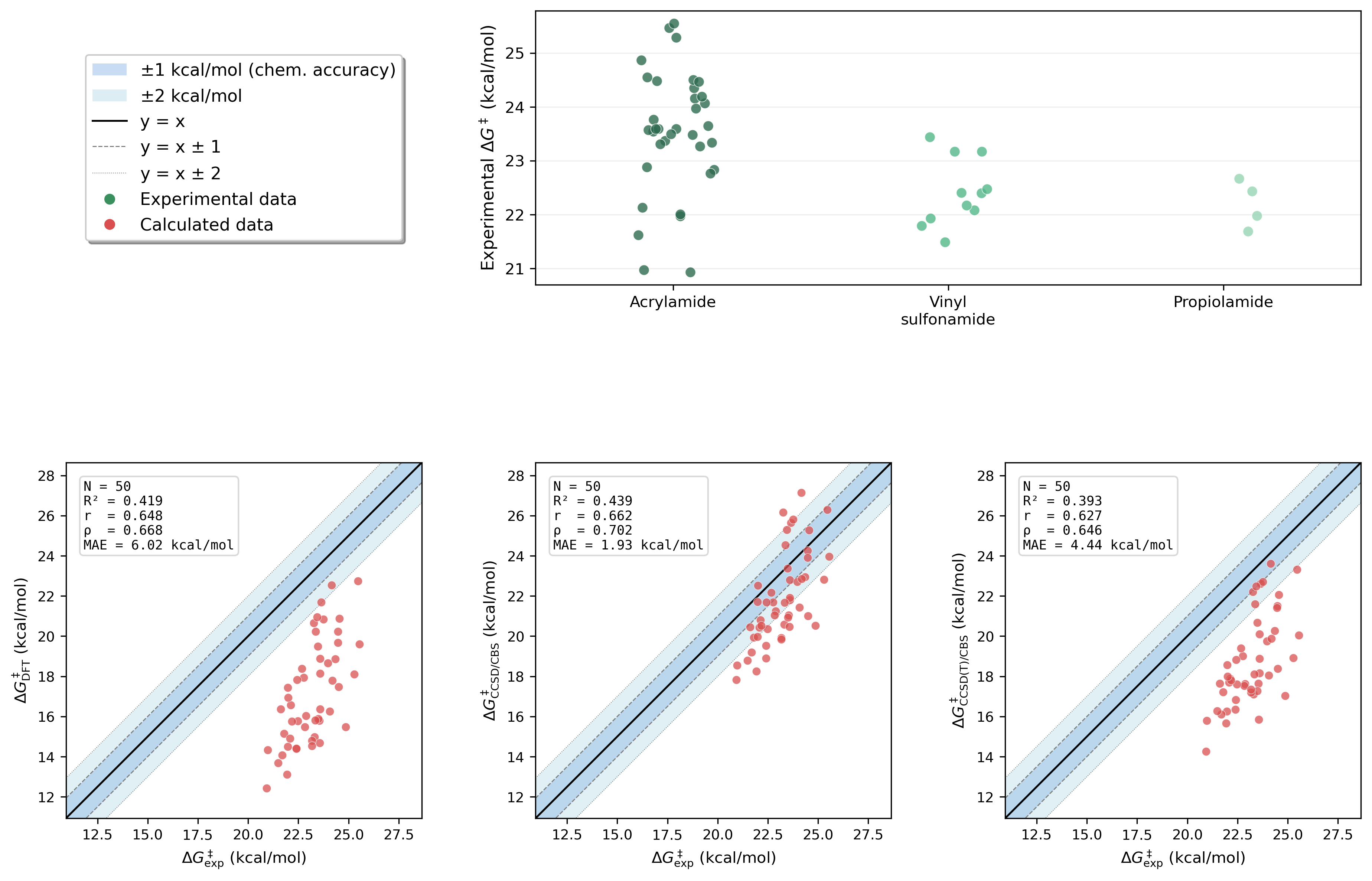}
  \caption{Benchmark dataset and method performance. \textbf{(a)}~Distribution of experimental activation free energies across the three warhead classes: acrylamides (35 compounds), vinyl sulfonamides (11), and propiolamides (4). \textbf{(b--d)}~Computed vs.\ experimental $\Delta G^{\ddagger}$ for DFT, CCSD/CBS, and CCSD(T)/CBS. Shaded bands indicate $\pm 1$~kcal/mol (chemical accuracy, dark) and $\pm 2$~kcal/mol (light). CCSD/CBS (panel~c) achieves the best overall accuracy (MAE = 1.93~kcal/mol, $\rho = 0.70$).}
  \label{fig:benchmark}
\end{figure}

\Cref{fig:benchmark} presents the benchmark dataset and method performance. Panel~(a) shows the distribution of experimental GSH reactivities across the three warhead classes: acrylamides (the largest class, including $\alpha$/$\beta$-substituted variants), vinyl sulfonamides, and propiolamides. Despite its widespread use in pharmaceutical computational chemistry, $\omega$B97X-D3BJ/6-311+G(d,p) achieves only $R^2 = 0.42$ with an MAE of 6.0~kcal/mol (panel~b). All DFT predictions underestimate the experimental barrier (mean signed error $= -6.0$~kcal/mol), indicating a consistent bias in how DFT describes the thiol--Michael addition transition state.

This level of accuracy is insufficient for meaningful reactivity ranking in drug design, where a 2~kcal/mol difference in barrier height corresponds to approximately a 30-fold change in GSH half-life. Such a difference represents a substantial change in intrinsic electrophile reactivity, a key property that must be controlled during covalent inhibitor optimization. GSH reactivity provides a measure of this intrinsic chemical reactivity, whereas productive covalent target engagement additionally depends on molecular recognition, binding affinity, warhead positioning, and the local protein environment. Nevertheless, DFT remains the \textit{de facto} standard for computational warhead assessment in the pharmaceutical industry, highlighting the urgent need for more accurate alternatives.

Without CBS correction, both CCSD (MAE = 7.1~kcal/mol) and CCSD(T) (MAE = 10.2~kcal/mol) perform worse than DFT, dominated by basis set incompleteness error in the cc-pVDZ basis~\cite{Dunning1989,Woon1993}. This underscores a critical point: expensive correlated calculations require proper basis set treatment.

CCSD/CBS achieves the lowest MAE of 1.9~kcal/mol with $R^2 = 0.44$ and Spearman $\rho = 0.70$ (\cref{fig:benchmark}, panel~c), approaching the threshold for chemically meaningful reactivity predictions. The improvement from CBS corrections (5--8~kcal/mol reduction in MAE) far exceeds the improvement from triple excitations (CCSD vs.\ CCSD(T)), indicating that basis set convergence is the dominant source of error for this reaction class. 

\begin{figure}[ht]
  \centering
  \includegraphics[width=0.95\textwidth]{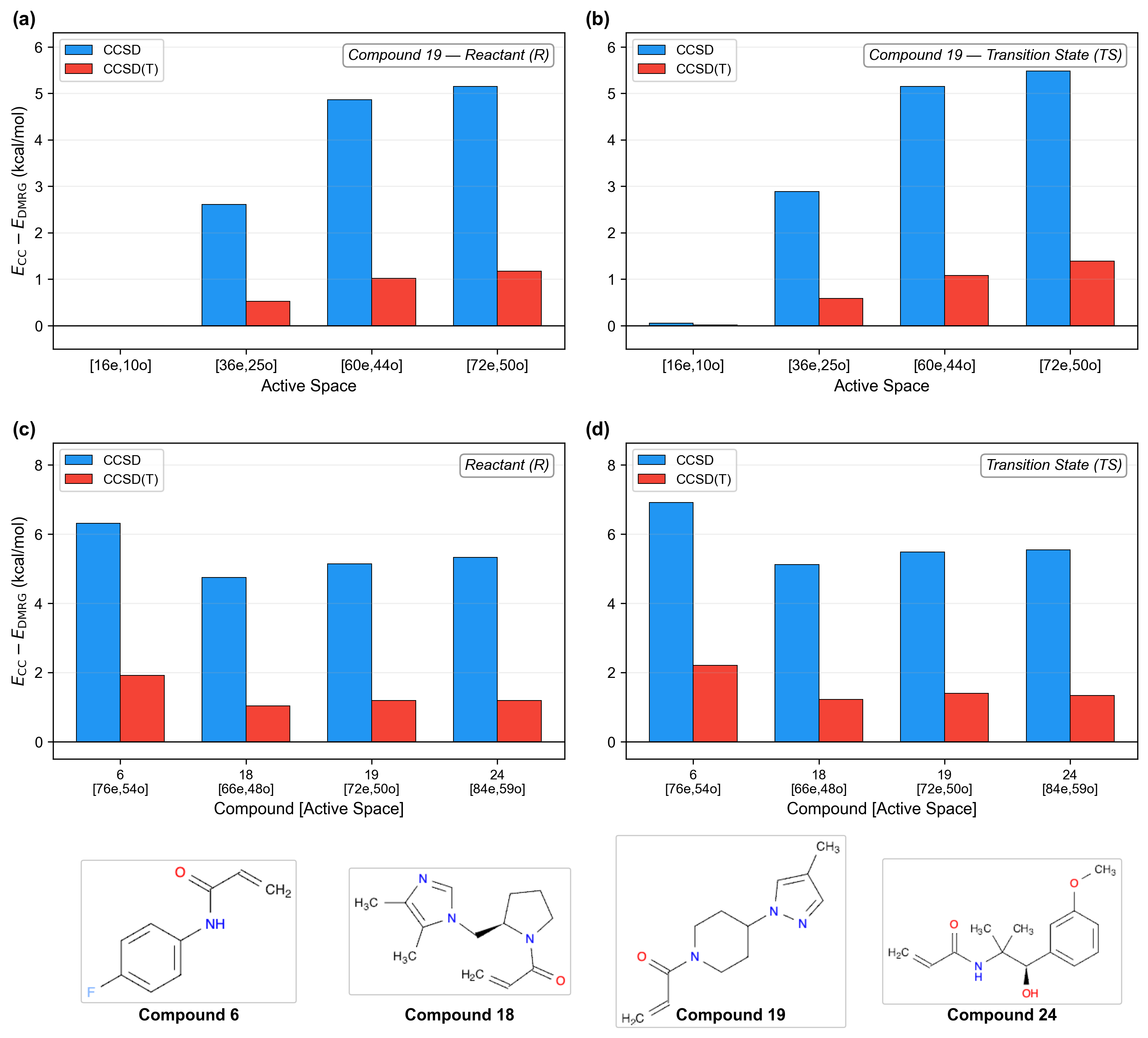}
  \caption{DMRG benchmark: signed energy error ($E_{\mathrm{CC}} - E_{\dmrg}$), with DMRG energies extrapolated to the infinite bond dimension limit ($M \to \infty$). \textbf{(a,b)}~Compound \textbf{19} across active spaces [16e,10o] to [72e,50o] for reactant and transition state, respectively. \textbf{(c,d)}~Compounds \textbf{6}, \textbf{18}, \textbf{19}, and \textbf{24} at their respective largest active spaces. CCSD errors of 5--7~kcal/mol (blue) are reduced to 1--2.2~kcal/mol by CCSD(T) (red). Despite large absolute errors, barrier errors remain small ($\leq$0.60~kcal/mol for CCSD, $\leq$0.29~kcal/mol for CCSD(T)) due to systematic cancellation between R and TS.}
  \label{fig:dmrg_analysis}
\end{figure}

\Cref{fig:dmrg_analysis} presents the DMRG benchmark, beginning with warhead \textbf{19} across four active spaces (panels~a,b) and extending to warheads \textbf{6}, \textbf{18}, and \textbf{24} at their respective active spaces (panels~c,d).

To ensure that the DMRG reference energies are well-converged, calculations were performed at bond dimensions $D = 500$, $1000$, and $1500$, and extrapolated to the $D \to \infty$ using the logarithmic Gaussian model~\cite{Zhai2025_logD} $E(D) = E_\infty + A \exp[-\kappa (\ln D)^2]$, which exploits the empirically observed linear relationship between $\ln|E(D) - E_\infty|$ and $(\ln D)^2$ in the large-$D$ regime. 
Full convergence data and extrapolation parameters are provided in the Supporting Information (Figures~S2 and S3, Tables~S2 and S3). We note that throughout this work, extrapolated DMRG energies are taken as the ground-truth reference within the chosen active space. Consequently, while the present analysis quantifies the correlation energy that coupled cluster misses and shows that this correction maps onto a tractable quantum circuit, it does not directly demonstrate a benefit of FTQC over extrapolated DMRG itself. For the active spaces studied here, classical DMRG provides high-quality reference energies; the practical advantage of FTQC over DMRG is expected to emerge for larger active spaces or systems where the bond-dimension truncation error becomes uncontrollable.

The signed energy error ($E_{\mathrm{CC}} - E_{\dmrg}$) reveals that coupled cluster overestimates (is less negative than) the DMRG energy for both the reactant and transition state. For compound \textbf{19} at the largest active space [72e,50o], CCSD lies 5.1--5.5~kcal/mol above DMRG, while CCSD(T) reduces this gap to $\sim$1.2--1.4~kcal/mol. This pattern is confirmed across the three additional compounds (panels~c,d): CCSD errors of 5--7~kcal/mol are typical, while CCSD(T) consistently reduces these to 1--2.2~kcal/mol. Compound~\textbf{6} shows the largest absolute errors (CCSD: $\sim$6.3-6.9~kcal/mol; CCSD(T): $\sim$1.9--2.2~kcal/mol), reflecting enhanced near-degeneracy effects from extended $\pi$-delocalization in that system.

Crucially, however, the magnitude of the error is nearly identical for the reactant and transition state at each active space (\cref{fig:dmrg_analysis}). For compound~\textbf{19}, the CCSD barrier error ($\Delta E^{\ddagger}_{\ccsd} - \Delta E^{\ddagger}_{\dmrg}$) remains below 0.34~kcal/mol at the largest active space, despite absolute errors exceeding 5~kcal/mol. CCSD(T) achieves even better cancellation ($\leq$0.21~kcal/mol) for compound~\textbf{19}. This cancellation arises because the missing correlation is similar in magnitude at both geometries.

To assess whether this error cancellation is specific to compound~\textbf{19} or reflects a general feature of thiol--Michael additions, we extended the DMRG analysis to three additional warheads, compounds \textbf{6}, \textbf{18}, and \textbf{24}, with active spaces ranging from [66e,48o] to [84e,59o] (\cref{fig:dmrg_analysis}, panels~c,d). As it is shown, despite large absolute errors (5--7~kcal/mol for CCSD (blue) and 1--2.2~kcal/mol for CCSD(T) (red)), barrier errors remain small ($\leq$0.60 kcal/mol for CCSD,
$\leq$0.29 kcal/mol for CCSD(T)) due to systematic cancellation between R and TS. 

\begin{figure}[ht]
  \centering
  \includegraphics[width=0.95\textwidth]{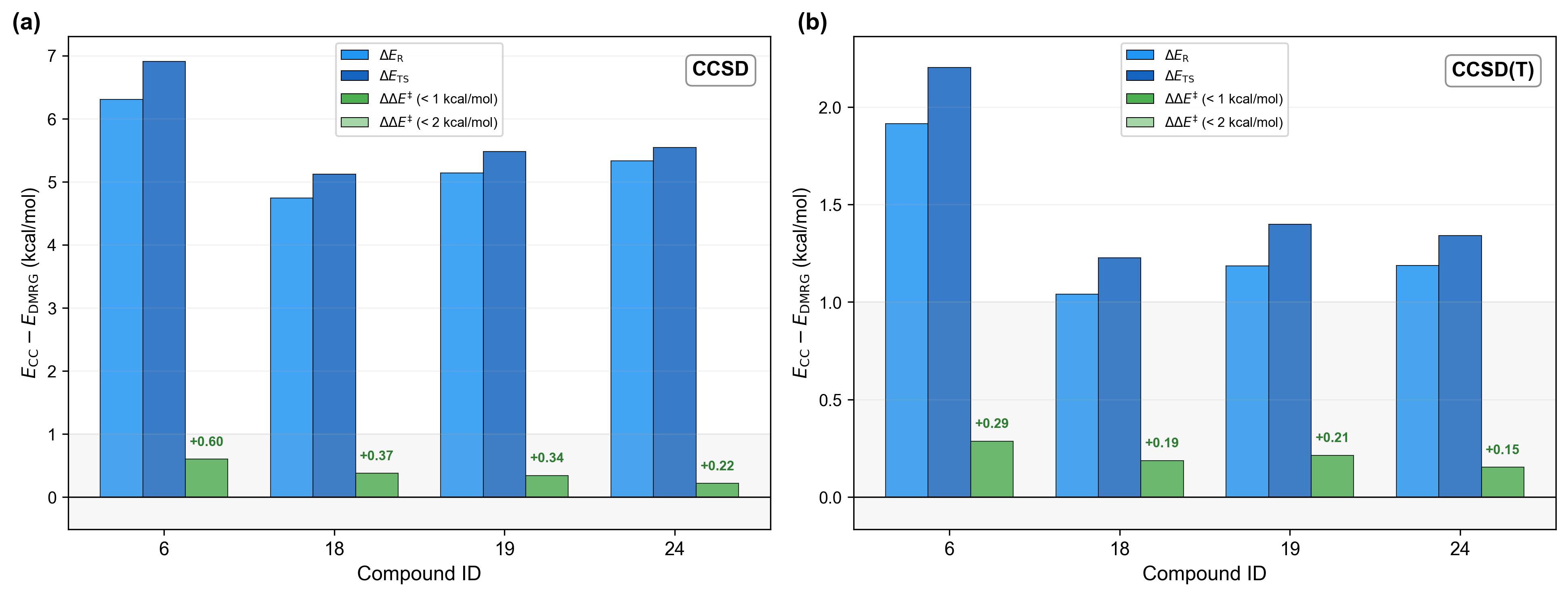}
  \caption{Error cancellation in reaction barriers, with DMRG energies extrapolated to the infinite bond dimension limit ($M \to \infty$). For each compound, the signed error ($E_{\mathrm{CC}} - E_{\dmrg}$) is shown for the reactant ($\Delta E_{\mathrm{R}}$), transition state ($\Delta E_{\mathrm{TS}}$), and the resulting barrier error ($\Delta\Delta E^{\ddagger}$, green). \textbf{(a)}~CCSD: despite absolute errors of up to 7~kcal/mol, barrier errors remain within $+0.60$~kcal/mol. \textbf{(b)}~CCSD(T): barrier errors within $+0.29$~kcal/mol. The green shaded band indicates $\pm$1~kcal/mol (chemical accuracy). The near-complete cancellation across structurally diverse warheads validates the coupled cluster barrier as a reliable foundation for the \ascore{} composite scheme.}
  
  \label{fig:error_cancellation}
\end{figure}

Furthermore, \Cref{fig:error_cancellation} decomposes the signed errors into reactant, transition state, and barrier contributions for each compound. For CCSD (\cref{fig:error_cancellation}a), the absolute errors at the reactant and transition state are consistently 5--6~kcal/mol for compounds \textbf{18}, \textbf{19}, and \textbf{24}, yet the resulting barrier errors are dramatically smaller: $+0.37$~kcal/mol for \textbf{18}, $+0.34$~kcal/mol for \textbf{19}, and $+0.22$~kcal/mol for \textbf{24}. For CCSD(T), the same pattern holds (\cref{fig:error_cancellation}b): absolute errors of 1.1--1.7~kcal/mol at R and TS yield barrier errors of $+0.19$, $+0.21$, and $+0.15$~kcal/mol for compounds \textbf{18}, \textbf{19}, and \textbf{24}, respectively.

 Compound~\textbf{6} stands out as having the largest absolute errors (CCSD: $\sim$6.3~kcal/mol at R, $\sim$6.9~kcal/mol at TS; CCSD(T): $\sim$1.9~kcal/mol at R, $\sim$2.2~kcal/mol at TS), reflecting the enhanced near-degeneracy associated with extended $\pi$-delocalization in this system. Notably, after extrapolation to the infinite bond dimension limit, all coupled cluster energies lie consistently above the DMRG reference for compound~\textbf{6}, confirming coupled cluster simply misses a larger fraction of correlation energy in this system. Nonetheless, the barrier error remains remarkably small: $+0.60$~kcal/mol for CCSD and $+0.29$~kcal/mol for CCSD(T), because the absolute errors cancel nearly perfectly between the reactant and transition state.

Taken together, the DMRG analysis across four compounds and active spaces up to [84e,59o] reveals a consistent picture: coupled cluster systematically underestimates the active-space correlation energy in absolute terms (amounting to 5--7~kcal/mol for CCSD), but the near-perfect cancellation between reactant and transition state errors yields barrier errors well within chemical accuracy ($\leq$0.60~kcal/mol for CCSD, $\leq$0.29~kcal/mol for CCSD(T)). The residual active-space correlation energy missed by CCSD represents the target for quantum correction via \ascore{}. Crucially, because this residual cancels so effectively in barriers, the active-space correction term in \ascore{} is intrinsically small ($<$0.60~kcal/mol across all benchmarked compounds). This has two practical consequences for FTQC. First, early fault-tolerant quantum hardware need only solve the active-space Hamiltonian exactly to push barrier predictions to chemical accuracy.
Second, even modestly sized active spaces ([36e,25o] for compound~\textbf{19}) already capture the essential correlation, meaning the quantum phase estimation circuit is projected to be within the resource budget of near-term FTQC hardware.
Here the value of FTQC is not to rescue an otherwise failing method, but to provide, in principle, certified sub-chemical-accuracy barriers---free from the uncontrolled error cancellation that coupled cluster relies upon---thereby offering the potential for more reliable rank-ordering of warhead reactivity in drug design campaigns where an incorrect prediction carries significant downstream costs.

The active spaces for the DMRG calculations were constructed using the automated valence active space (AVAS) method~\cite{Sayfutyarova2017}. The active space included thiolate sulfur 3$s$, 3$p$, and 3$d$ functions, together with 2$s$/2$p$ functions on the warhead carbon, oxygen, and nitrogen atoms near the site of thiol--Michael addition.
For compound~\textbf{19}, we expanded the selection from [16e,10o] through [36e,25o] and [60e,44o] to [72e,50o], progressively incorporating the carbonyl oxygen, amide nitrogen, and heterocyclic $\pi$ system. 
This hierarchical expansion allows us to monitor convergence of both absolute and relative DMRG energies with respect to the active space. Compounds \textbf{6}, \textbf{18}, and \textbf{24} were each treated at a single, large AVAS-selected space ([76e,54o], [66e,48o], and [84e,59o], respectively) that encompasses the full conjugated framework adjacent to the warhead. Notably, the largest active space, [84e,59o] for compound~\textbf{24}, includes six aromatic ring carbons and three oxygen 2$p$ lone pairs from the methoxy-substituted aryl moiety, reflecting the extended $\pi$-delocalization in that system.

\begin{figure}[ht]
  \centering
  \includegraphics[width=0.95\textwidth]{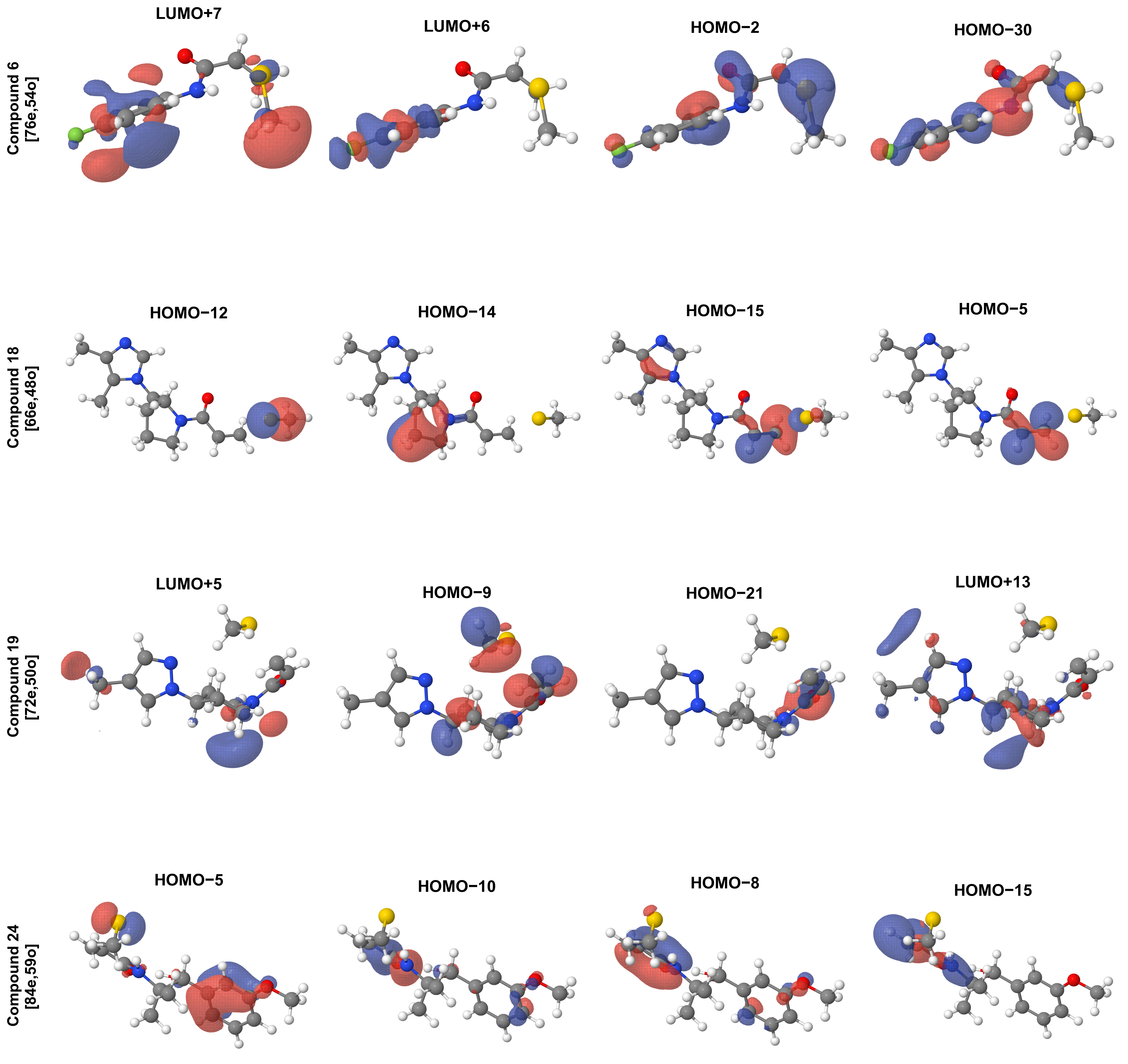}
  \caption{The four active-space orbitals with the highest single-orbital entropies
$s_i^{(1)}$
at the transition-state geometry. Each row shows the selected orbitals for a given compound: \textbf{6}~[76e,54o] (top), \textbf{18}~[66e,48o], \textbf{19}~[72e,50o], and \textbf{24}~[84e,59o] (bottom). Compound~\textbf{6} features LUMO-derived virtual orbitals among the most entangled, reflecting the extended $\pi$-delocalization into the chloroaryl ring that drives larger absolute CC errors. Compound~\textbf{19} shows entanglement concentrated in deep occupied and high virtual orbitals away from the frontier, consistent with its more localized reactive center and near-perfect error cancellation. Blue and red lobes denote opposite orbital phases; isovalue = 0.04~a.u.}
  \label{fig:frontier_orbitals}
\end{figure}

\Cref{fig:frontier_orbitals} provides insight into the nature of the active-space correlation by displaying the four molecular orbitals with the highest single-orbital entropy $s_i^{(1)}$~\cite{Legeza2003,Rissler2006,Stein2016_JCTC_autosel} for each compound at the transition state geometry. The single-orbital entropy quantifies how strongly an orbital is entangled with the remaining active space and serves as a measure of multiconfigurational character~\cite{Stein2016_JCTC_autosel}. All four compounds exhibit $Z_{s(1)}$ values in the borderline regime ($0.15$--$0.19$), while maximum single-orbital entropies ($0.22$--$0.29$) exceed the proposed multireference threshold of $0.14$~\cite{Stein2016_JCTC_autosel}, confirming that each system features significant static correlation. Compound~\textbf{6} has the highest $Z_{s(1)}$ value ($0.189$) and with low-lying virtual orbitals (LUMO+6, LUMO+7) among the most entangled, reflecting extensive $\pi$-delocalization into the chloroaryl ring---consistent with the larger absolute CC errors observed for this compound. In compound~\textbf{19}, entanglement is concentrated in deeper occupied and higher virtual orbitals away from the HOMO--LUMO frontier, consistent with a more localized reactive center and near-perfect error cancellation across all active spaces. These orbital signatures suggest that the degree of active-space entanglement can serve as a qualitative diagnostic for predicting when an explicit active-space solver---classical DMRG today, quantum phase estimation on FTQC hardware tomorrow---becomes necessary.

The findings above motivate the \ascore{} composite scheme (\cref{eq:ascore}). The classical CC baseline provides excellent barriers due to error cancellation, but the correlation energy missed in absolute terms represents an opportunity for quantum enhancement. Specifically:

\begin{enumerate}
  \item For current pharmaceutical use, CCSD/CBS with DFT thermal corrections provides improved accuracy and modestly improved rank-ordering (MAE $\approx$ 1.9~kcal/mol, Spearman $\rho = 0.70$) for warhead reactivity prediction, far surpassing the DFT-only approach commonly employed.

  \item For \textbf{early FTQC} (hundreds to low thousands of logical qubits), the active-space correction in \ascore{} provides a well-defined, bounded computational target. The active-space term can be solved exactly via quantum phase estimation within CAS($N_e$, $N_o$), with the active space defined by AVAS selection. Our DMRG benchmarks on compound~\textbf{19} indicate that a [36e,25o] active space already captures the essential physics. The DMRG analysis, used here as a classical proxy for the quantum active-space solver, shows that favorable error cancellation leaves only a small residual active-space correction ($<$0.34~kcal/mol for compound~\textbf{19} and $\leq$0.60~kcal/mol across all four benchmarked warheads); consequently, an early-FTQC device capable of treating these moderately sized active spaces can capture the missing correlation needed to elevate the CC/CBS baseline to sub-chemical-accuracy predictions.

  \item For \textbf{scaled FTQC}, progressively larger active spaces become accessible via quantum phase estimation, systematically recovering additional static and dynamic correlation beyond the early-FTQC regime. The \ascore{} framework provides a natural accuracy ladder: as qubit counts grow, the active-space solver can treat increasingly large CAS($N_e$, $N_o$) spaces, reducing reliance on the perturbative CC/CBS baseline. We note that the DMRG results presented here serve as an approximate classical surrogate for the fault-tolerant quantum solver; while DMRG provides near-exact solutions for the moderate active spaces studied, it incurs a systematic bond-dimension truncation error that QPE on a scaled quantum device would eliminate entirely.
\end{enumerate}

The \ascore{} decomposition is given by \cref{eq:ascore}, where the active-space correction quantifies the multireference correlation missed by coupled cluster and provides the natural target for quantum phase estimation on early FTQC hardware.

\begin{figure}[ht]
  \centering
  \includegraphics[width=0.85\textwidth]{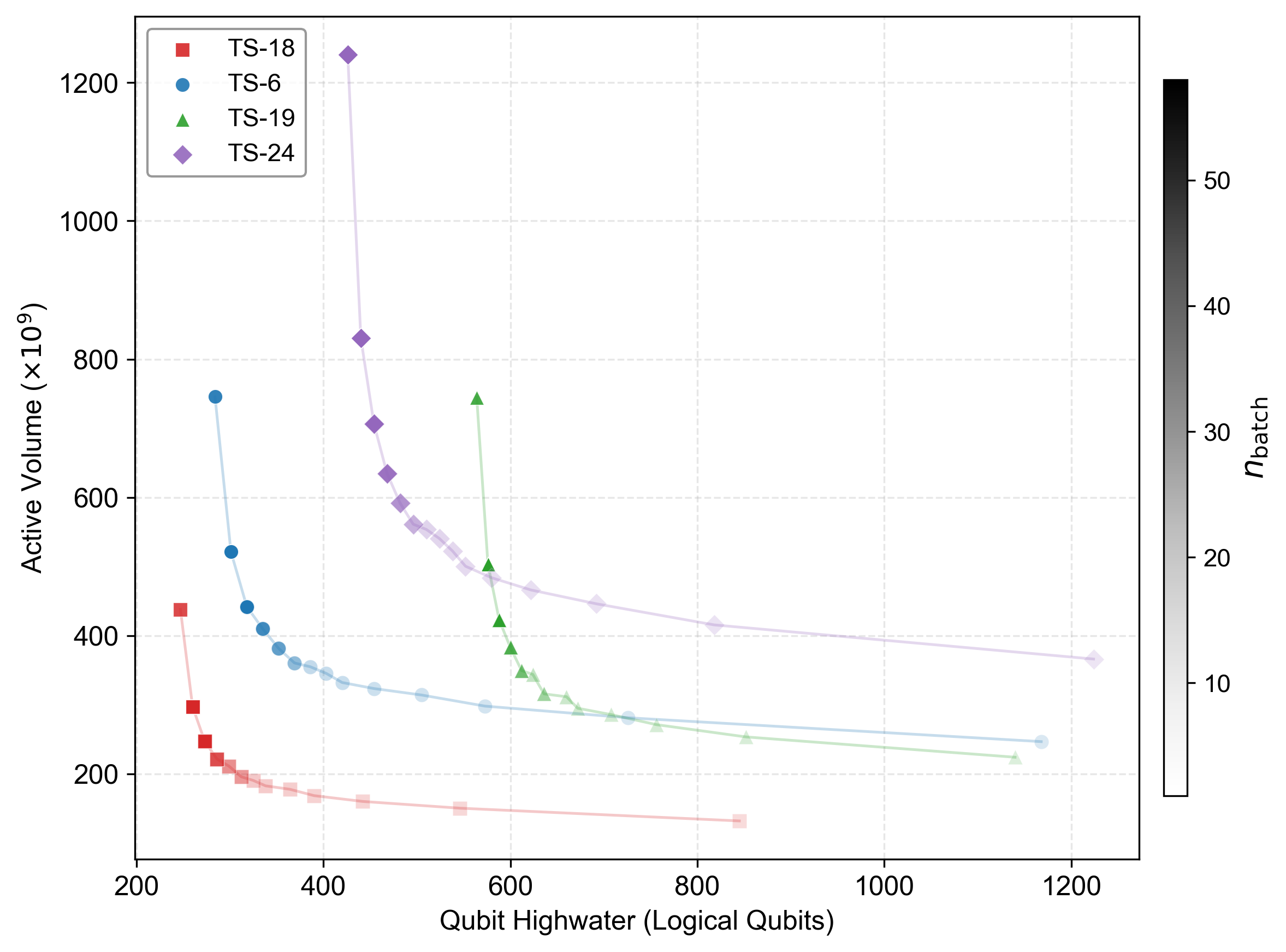}
      \caption{Space--time tradeoff for quantum phase estimation on the four benchmark transition states. Each curve traces the qubit highwater mark (logical qubits) versus active volume as the angle batching parameter $n_{\mathrm{batch}}$ is varied. Increasing $n_{\mathrm{batch}}$ reduces the logical-qubit requirement at the expense of greater active volume. The color intensity indicates the batching parameter, with darker points corresponding to larger $n_{\mathrm{batch}}$. TS-18 requires the fewest resources (247--845 logical qubits), while TS-19 is the most demanding (564--1140 logical qubits). Note that $\lambda_{THC}$ = 149.0, 123.1, 128.7, 175.8~\Ha{} for TS 6, 18, 19, and 24 accordingly.
  }
  \label{fig:resource_estimate}
\end{figure}

To translate the \ascore{} framework into concrete hardware requirements, we performed quantum resource estimation for all four benchmark transition states using quantum phase estimation (QPE) circuits compiled for a fault-tolerant architecture (\cref{fig:resource_estimate}). 
The key tunable parameter is the number of batches $n_{\mathrm{batch}}$ used to load the Givens rotation angles, which controls the space--time tradeoff. Increasing $n_{\mathrm{batch}}$ reduces the logical-qubit requirement at the expense of larger active volume. The active volume measures the computational cost in terms of the number of logical blocks required to execute the circuit~\cite{Caesura2025, litinski2022active}.

The QPE circuits employ the block-invariant symmetry-shifted tensor hypercontraction (BLISS-THC) Hamiltonian representation~\cite{Caesura2025}, which combines two complementary cost-reduction strategies. First, tensor hypercontraction (THC)~\cite{Lee2021_THC} factorizes the two-electron repulsion integrals into a product of lower-rank auxiliary matrices, $(pq|rs) \approx \sum_{\mu\nu} \chi_{p\mu}\,\chi_{q\mu}\,\zeta_{\mu\nu}\,\chi_{r\nu}\,\chi_{s\nu}$, reducing the number of unique coefficients entering the qubitization-based block encoding from $\mathcal{O}(N^4)$ to $\mathcal{O}(N^2)$, and enabling more efficient implementations
of the qubitization walk operator. Second, the block-invariant symmetry shift (BLISS)~\cite{Loaiza2023_BLISS} exploits the fixed electron number of the target state to subtract a symmetry-dependent operator $\hat{T}$ that vanishes within the desired symmetry sector while modifying the Hamiltonian in other sectors. This reduces the one-norm $\lambda$ of the block-encoded Hamiltonian; because the total number of walk-operator applications in QPE scales as $\mathcal{O}(\lambda/\epsilon)$ for target energy precision $\epsilon$, even a modest $\lambda$ reduction translates directly into fewer Toffoli gates and shorter circuits. Together, BLISS-THC provides a compact Hamiltonian representation with a reduced block-encoding normalization~\cite{Caesura2025}, enabling the resource estimates presented below.

It is worth noting that the quantum resource estimates reported here are specific to the BLISS-THC Hamiltonian representation, and several alternative approaches exist that can yield different resource requirements. Earlier approaches exploited the sparsity of the electronic Hamiltonian~\cite{Berry2019_sparse} or employed double factorization (DF)~\cite{Motta2021_DF,vonBurg2021} to reduce the complexity of qubitized quantum phase estimation. More recently, Low \textit{et al.}~\cite{Low2025_Spectral} introduced double-factorized tensor hypercontraction (DFTHC), which combines features of DF and THC to obtain more efficient Hamiltonian representations. When combined with spectral amplification, this approach can further reduce the cost of quantum phase estimation by exploiting a sum-of-squares representation of the electronic Hamiltonian. These developments highlight how improvements in Hamiltonian factorization and quantum simulation algorithms can significantly reduce quantum resource requirements. We are currently developing an in-house tensor factorization approach, with preliminary results indicating further reductions in quantum resource requirements compared to existing methods. These results will be reported in a forthcoming publication.

At one extreme ($n_{\mathrm{batch}} = 1$), the circuits require 845--1224 logical qubits across the four compounds but minimize the active volume ($132$--$366 \times 10^9$). Increasing $n_{\mathrm{batch}}$ reduces the number of logical qubits by loading the Givens rotation angles in sequential batches, at the expense of greater active volume. At maximum batching, the qubit count decreases to 247--426, while the active volume increases by $3$--$4\times$. Between these limits, the tradeoff exhibits diminishing returns, with additional batching eventually producing only modest reductions in qubit count. For example, TS-18 reaches approximately 260 logical qubits at an active volume of $297 \times 10^9$ for $n_{\mathrm{batch}} = 24$, beyond which reducing the qubit count to 247 requires a further $\sim$47\% increase in active volume.

These resource estimates demonstrate that all four active-space calculations can be implemented with $\mathcal{O}(10^2$--$10^3)$ logical qubits, although practical feasibility also depends on the total computational cost. Importantly, the space--time tradeoff provides flexibility to match the computation to hardware constraints, where a device with more qubits can exploit lower $n_{\mathrm{batch}}$ to reduce active volume, while a qubit-constrained device may be able execute the calculation by increasing $n_{\mathrm{batch}}$ at the expense of greater active volume. The smallest compound (TS-18, [66e,48o]) requires as few as 247 logical qubits, while even the largest (TS-24, [84e,59o]) requires only 426 logical qubits at maximum batching. These results extend previous resource estimates for pharmaceutically relevant electronic-structure calculations~\cite{Blunt2022} and identify concrete logical-qubit and active-volume requirements for early FTQC applications in drug discovery.
\section{Conclusions}
\label{sec:conclusions}

We have presented a systematic evaluation of quantum chemical methods for predicting covalent warhead reactivity, with the explicit goal of identifying where fault-tolerant quantum computing can deliver pharmaceutical value.

Despite its widespread use in pharmaceutical modeling, DFT ($\omega$B97X-D3BJ/6-311+G(d,p)) achieves only $R^2 = 0.42$ and MAE = 6.0~kcal/mol for GSH reactivity prediction across diverse warhead classes---an accuracy insufficient for reliable reactivity ranking in drug design. Coupled cluster methods offer a path forward, but only when paired with proper basis set treatment: without CBS extrapolation, both CCSD and CCSD(T) in the cc-pVDZ basis perform \textit{worse} than DFT. With density-corrected CBS extrapolation, CCSD/CBS achieves the best overall accuracy (MAE = 1.9~kcal/mol), demonstrating that basis set convergence is the primary bottleneck for this reaction class.

DMRG benchmarks across four structurally diverse warheads, with energies extrapolated to the infinite bond dimension limit, reveal that coupled cluster misses up to 7~kcal/mol of correlation energy in absolute terms, yet cancellation between reactant and transition state errors reduces the barrier error to $\leq$0.60~kcal/mol for CCSD and $\leq$0.29~kcal/mol for CCSD(T) in all cases. For compound~\textbf{19}, this cancellation is robust across active spaces from [16e,10o] to [72e,50o] ($<$0.34~kcal/mol for CCSD). Even compound~\textbf{6}, which exhibits the largest absolute errors due to extended $\pi$-delocalization, maintains barrier errors well within chemical accuracy ($+0.60$~kcal/mol for CCSD, $+0.29$~kcal/mol for CCSD(T)).

Looking forward, this work establishes several directions for connecting FTQC to pharmaceutical applications. Natural extensions include warheads with genuine multireference character (e.g., strained heterocycles, radical intermediates), where error cancellation may break down and quantum corrections become essential; integration of \ascore{} with quantum resource estimation to identify the minimal hardware specifications needed to improve upon classical CCSD/CBS; and application to other pharmaceutical endpoints such as binding free energies and metabolic stability, where the same composite quantum--classical philosophy may yield practical advantages. More broadly, this approach provides a route for evaluating new computational capabilities against the accuracy requirements of a pharmaceutical decision, rather than introducing them independently of the drug-discovery workflow. We emphasize that the DMRG calculations presented here serve as the ground-truth reference; this work therefore demonstrates the value of an exact active-space solver relative to coupled cluster, rather than directly demonstrating a benefit of FTQC over extrapolated DMRG for the specific active spaces studied. By starting from an experimentally validated pharmaceutical metric and working backward to quantum resource requirements, this work provides a template for evaluating potential quantum advantage in drug discovery.

\section{Computational Methods}
\label{sec:methods}

\begin{figure}[ht]
  \centering
  \includegraphics[width=\textwidth]{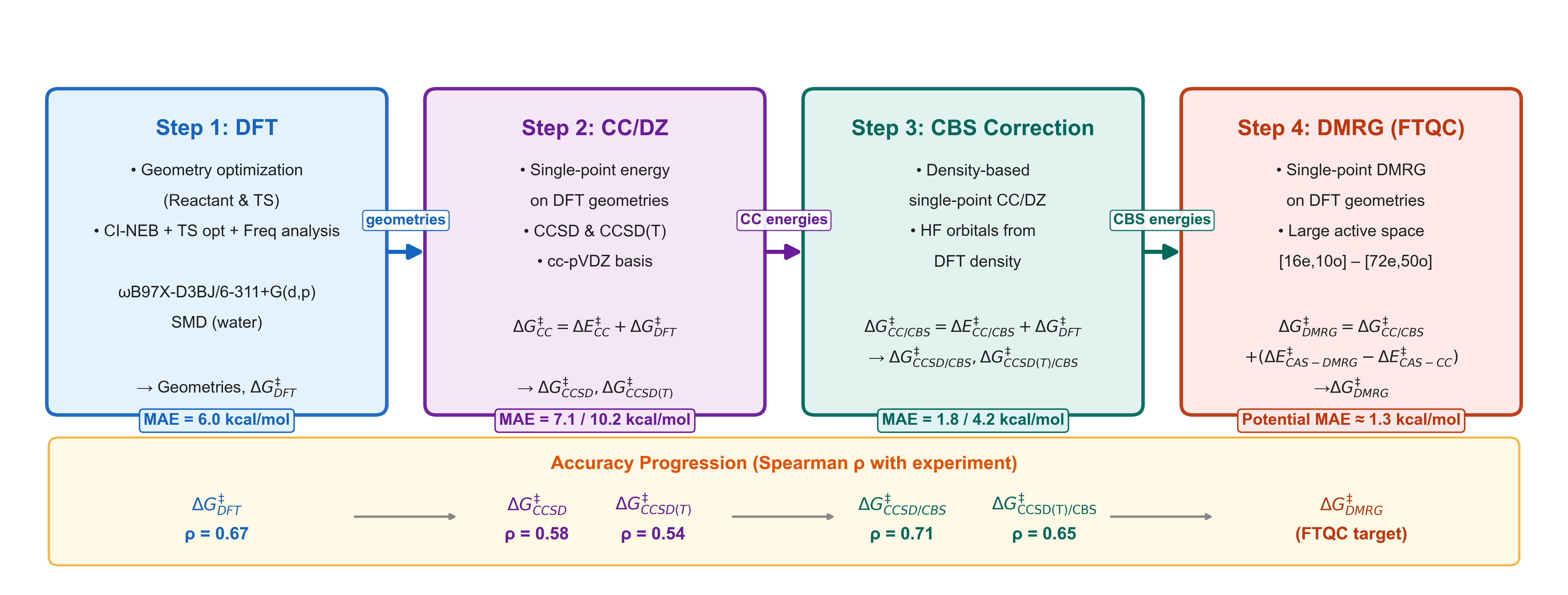}
    \caption{Overview of the multilevel energy-correction workflow. Starting from DFT geometries (Step~1), single-point coupled cluster energies are computed in a cc-pVDZ basis (Step~2), followed by density-based CBS extrapolation (Step~3), and finally an active-space correction via DMRG (Step~4). In the final step, CAS-CC and CAS-DMRG calculations are performed using the same active space and one-electron basis set. The difference, $(E_{\mathrm{CAS\textrm{-}DMRG}} - E_{\mathrm{CAS\textrm{-}CC}})$, therefore isolates the multireference correlation missing from coupled cluster within that active space and defines the correction naturally targeted by quantum phase estimation on early fault-tolerant quantum computers. Mean absolute errors (MAE) relative to experiment are shown beneath each step, while Spearman $\rho$ values are reported in the accuracy progression bar.}

  \label{fig:workflow}
\end{figure}

\textbf{Benchmark dataset.} We assembled a benchmark set of 50 covalent warheads spanning acrylamides (including $\alpha$/$\beta$-alkyl-substituted variants), propiolamides, and vinyl sulfonamides, drawn from experimental GSH reactivity studies by Ward \textit{et al.}~\cite{Ward2013}, Cee \textit{et al.}~\cite{Cee2015}, and Flanagan \textit{et al.}~\cite{Flanagan2014}. Experimental GSH half-lives ($t_{1/2}$) range from 4 to 10{,}000~minutes. Experimental activation free energies were derived from half-lives via transition state theory:
\begin{equation}
  \Delta G^{\ddagger}_{\mathrm{exp}} = RT \ln\!\left(\frac{k_B T}{h} \cdot t_{1/2} / \ln 2\right),
  \label{eq:dG_exp}
\end{equation}
yielding a range of approximately 20--26~kcal/mol.

Activation free energies were computed as:
\begin{equation}
  \Delta G^{\ddagger} = (E_{\mathrm{TS}} - E_{\mathrm{R}} - E_{\mathrm{MeS^-}}) + \Delta G_{\mathrm{DFT}}^{\mathrm{corr}},
  \label{eq:barrier}
\end{equation}
where $\Delta G_{\mathrm{DFT}}^{\mathrm{corr}}$ encompasses solvation, thermal, and entropic corrections obtained from DFT, while $E_{\mathrm{TS}}$, $E_{\mathrm{R}}$, and $E_{\mathrm{MeS^-}}$ come from correlated wave function calculations.

\textbf{DFT calculations.} All DFT calculations were performed with ORCA~6.0.1~\cite{ORCA6} at the $\omega$B97X-D3BJ/6-311+G(d,p) level of theory with the SMD implicit solvation model (water). Geometry optimizations used default convergence criteria (energy change $< 5 \times 10^{-6}$~E$_h$, max gradient $< 3 \times 10^{-4}$~E$_h$/bohr). Transition states were located using climbing-image nudged elastic band (CI-NEB) calculations to generate an initial TS guess, followed by refinement with the OptTS eigenvector-following saddle-point optimizer in ORCA (default settings: initial Hessian from the Alml\"of model, step size trust radius of 0.3~bohr, energy-weighted step). Each transition state was verified by a single imaginary frequency corresponding to the C--S bond forming mode. Thermal contributions to the free energy ($\Delta G_{\mathrm{thermal}}$) were obtained from the harmonic oscillator/rigid rotor approximation at 298.15~K. (See section S1 in SI)

\textbf{Coupled cluster calculation with CBS correction} Single-point energies were computed at the CCSD and CCSD(T) levels using the cc-pVDZ basis set on DFT-optimized geometries. Complete basis set (CBS) quality correlation energies were obtained through density-based correction on single-point CC/DZ energies., which employ short-range Perdew-Burke-Erznerhof (PBE)\cite{PBE1, PBE2, PGG2006} functional on the densities constructed from Hartree--Fock orbitals~\cite{loos2019,molpro_dbcbs}. This saves the cost of computing correlated wave function theory calculations with the larger basis set.  The Hatree Fock energies are extrapolated using an exponential ansatz. \cite{Halkier_JCP_1999, Jensen_2005} (See sec SS2.2 in SI)

\textbf{ DMRG (reference) calculations.} To assess the accuracy of coupled cluster methods for this reaction class, we performed DMRG calculations on four warheads (\textbf{6}, \textbf{18}, \textbf{19}, and \textbf{24}) at reactant and transition state geometries. For compound~\textbf{19}, active spaces were systematically expanded from [16e,10o] to [72e,50o] to study convergence behavior; compounds \textbf{6}, \textbf{18}, and \textbf{24} were each computed at their respective automated valence active space (AVAS)~\cite{Sayfutyarova2017} selected active spaces ([76e,54o], [66e,48o], and [84e,59o]). DMRG calculations employed the \textsc{block2} code with bond dimensions $M = 500$, $1000$, and $1500$, and $S_z$ symmetry in the cc-pVTZ basis. Energies were extrapolated to the infinite bond dimension limit ($M \to \infty$) using an exponential model $E(D) = E_\infty + A \cdot \exp[-\kappa (\ln D)^2]$ following Zhai \textit{et al.}~\cite{Zhai2025_logD}, where $E_\infty$, $A$, and $\kappa$ are determined by nonlinear least-squares regression. These extrapolated energies provide a near-exact reference within the chosen active space, allowing direct quantification of the correlation energy missed by coupled cluster. (See section SS3.2 for more details)

\textbf{The \ascore{} composite scheme.} We employ \ascore{} (Additive--Subtractive COmposite Reaction Energy) as a systematic composite energy framework for early FTQC workflows. The reaction free energy for $A + B \to AB$ is decomposed as:
\begin{equation}
\begin{split}
  \Delta G^{A+B \to AB} \approx\; 
  & \underbrace{(E_{\mathrm{CC}}^{AB} - E_{\mathrm{CC}}^{A\cdots B})}_{\text{CC baseline}} \\
  & + \underbrace{(E_{CBS}^{AB} - E_{CBS}^{A} - E_{CBS}^{B})}_{\text{Complete Basis Set correction}}\\
  & + \underbrace{(E_{\casdmrg}^{AB} - E_{\mathrm{CAS\textrm{-}CC}}^{AB}) - (E_{\casdmrg}^{A\cdots B} - E_{\mathrm{CAS\textrm{-}CC}}^{A\cdots B})}_{\text{Active-space correction (FTQC target)}} \\
  & + \underbrace{(G_{\dft,T}^{AB} - G_{\dft,T}^{A} - G_{\dft,T}^{B})}_{\text{Solvation + Thermal + Entropy}}
\end{split}
\label{eq:ascore}
\end{equation}

, where $A\cdots B$ denotes the non-interacting complex with the fragments separated by ${\sim}\,100$~\AA{}. The three terms serve complementary roles:
\begin{itemize}
  \item \textbf{CC baseline}: Coupled cluster captures the bulk of dynamic correlation and benefits from systematic error cancellation in relative energies.
  \item \textbf{Active-space correction}: The difference between DMRG (or a quantum solver) and the CC energy restricted to the active space quantifies the multireference correlation missed by CC. This term maps directly onto quantum phase estimation circuits and represents the natural target for early FTQC hardware.
  \item \textbf{CBS correction}: CBS correction, as described above, corrects for the basis set incompleteness error.
  \item \textbf{Solvation/thermal/entropic term}: Solvation, vibrational, rotational, and entropic contributions, which are well-described by DFT and do not require quantum resources.
\end{itemize}

The key insight is that early FTQC need not solve the entire electronic structure problem. Instead, it only needs to provide the active-space correction on top of a classical CC baseline.

\textbf{Model limitations.} Several approximations in the present workflow merit discussion. First, solvation is treated with an implicit continuum model (SMD), which neglects specific solute--solvent hydrogen bonding interactions that can modulate barrier heights by 1--3~kcal/mol for thiol addition reactions~\cite{Birkholz2020}. Second, methanethiolate (MeS$^-$) is used as a computationally tractable surrogate for the full glutathione tripeptide; while this is standard practice in the literature~\cite{Cee2015,Birkholz2020}, it neglects steric and electrostatic effects of the glutathione backbone that may differentially affect barriers across warhead classes. Third, entropic contributions are estimated using the rigid-rotor harmonic-oscillator (RRHO) approximation, which can be inaccurate for low-frequency, large-amplitude motions and, when applied to a single optimized structure, neglects contributions from thermally accessible conformers.\cite{Grimme2012,Kundu2016,Pracht2021} These approximations are common to most computational studies of warhead reactivity and are unlikely to be the dominant source of error relative to the electronic structure treatment, but they should be borne in mind when interpreting quantitative predictions.

\FloatBarrier
\begin{acknowledgments}
\textbf{Author contributions.}
B.Z.\ and A.K.\ conceived and designed the study. B.Z.\ performed all electronic structure calculations (DFT, CCSD, CCSD(T), DMRG), employed the \ascore{} framework.
C.M.\ contributed to the DMRG methodology and CBS implementation.
B.P.\ performed some of the CBS implementation.
A.M.\ contributed to the active space selection.
P.B.\ contributed to dataset curation and selection.
C.C.\ contributed to the quantum resource estimate computation.
A.K.\ supervised the project and contributed to the CBS implementation.
All authors reviewed and edited the final manuscript.

\textbf{Acknowledgments.}
The authors thank the broader PsiQuantum applications team for stimulating discussions on multireference methods and quantum resource estimation.
\end{acknowledgments}
\clearpage
\section*{Supporting Information}
\setcounter{section}{0}
\setcounter{figure}{0}
\setcounter{table}{0}
\setcounter{equation}{0}
\renewcommand{\thesection}{S\arabic{section}}
\renewcommand{\thesubsection}{\thesection.\arabic{subsection}}
\renewcommand{\thefigure}{S\arabic{figure}}
\renewcommand{\thetable}{S\arabic{table}}
\renewcommand{\theequation}{S\arabic{equation}}

\section{DFT Geometry Optimization and Transition State Search}
\label{sec:si_dft}

All density functional theory (DFT) geometry optimizations and transition state searches were performed using ORCA~6.0.1~\cite{ORCA6} at the $\omega$B97X-D3BJ/6-311+G(d,p) level of theory with the SMD implicit solvation model parameterized for water.

\subsection{Reactant complex generation}
For each of the 50 warheads, the reactant complex was constructed by placing methanethiolate (MeS$^-$) in an orientation that allows nucleophilic attack on the electrophilic carbon of the warhead. The MeS$^-$ anion serves as a computationally tractable model nucleophile for the cysteine residue of the glutathione tripeptide. Initial geometries were generated from SMILES strings using RDKit, followed by constrained optimization at the PM3 level to orient the thiolate toward the $\beta$-carbon (Michael acceptors) or terminal carbon (propiolamides).

\subsection{Transition state search protocol}
Transition states were located using a two-step protocol:
\begin{enumerate}
  \item \textbf{CI-NEB path.} A climbing-image nudged elastic band (CI-NEB) calculation with 8 images was performed between the reactant complex and the product (thioether adduct) to generate an initial transition state guess. The highest-energy image from the CI-NEB path was used as the starting point for saddle-point optimization.
  \item \textbf{Eigenvector-following saddle-point optimization.} The CI-NEB guess was refined using the OptTS optimizer in ORCA, which employs eigenvector-following along the lowest Hessian eigenvalue corresponding to the C--S bond-forming mode. Convergence criteria were: energy change $<5\times10^{-6}$~E$_h$, maximum gradient $<3\times10^{-4}$~E$_h$/bohr, and RMS gradient $<1\times10^{-4}$~E$_h$/bohr.
\end{enumerate}

Each optimized transition state was verified by frequency analysis to confirm a single imaginary frequency (typically $\nu^{\ddagger} \approx 300$--$500i$~cm$^{-1}$) corresponding to the C--S bond-forming/breaking mode. Thermal contributions to the Gibbs free energy ($\Delta G_{\mathrm{thermal}}$) were obtained from the harmonic oscillator/rigid rotor/ideal gas partition function at $T = 298.15$~K and $P = 1$~atm.

\section{Coupled Cluster Calculations}
\label{sec:si_cc}

\subsection{Standard CCSD and CCSD(T)}
Single-point coupled cluster energies at the CCSD and CCSD(T) levels were computed in the cc-pVDZ basis set on the DFT-optimized geometries. Core electrons were frozen in all coupled cluster calculations (i.e., only valence electrons were correlated). The T1 diagnostic~\cite{Lee1989} was monitored to flag potential multireference character; all 50 warhead systems exhibited $T_1 < 0.025$, consistent with predominantly single-reference electronic structures.

\subsection{Complete Basis Set (CBS) correction}
The Hatree-Fock energies are extrapolated to complete basis set limit using an exponential ansatz,\cite{Halkier_JCP_1999, Jensen_2005}
\begin{equation}
  \label{eq:std_hf}
    E_{\text{HF},x} = E_{\text{HF}, \infty} + A\, \exp(-1.5x),
\end{equation}
where $x$ denotes the cardinal number of the basis set. We used a three-point extrapolation using  $x=2,3,4$ for the cc-pVXZ basis sets, where X=D,T,Q. 

Such point-wise extrapolation for correlation (C) energy is expensive as it requires multiple correlated wave-function calculations with increasingly larger basis sets. To avoid that, here we adopt a density-based basis set correction of the correlation energies, where we employ a short-range Perdew-Burke-Erznerhof (PBE)\cite{PBE1, PBE2, PGG2006} functional on the densities constructed from Hartree--Fock orbitals~\cite{loos2019,molpro_dbcbs} with a cc-pVDZ basis set,
\begin{equation}
  E_{\text{C}, \infty} \approx E_{\text{C}}^{\text{cc-pVDZ}} + \bar{E}^{\text{sr-PBE}}[n_{\text{HF}}^{\text{cc-pVDZ}}],
\end{equation}
Therefore, the CBS correction for the total electronic ground state energy becomes,
\begin{equation}
  E_{\text{CBS}} = (E_{\text{HF}, \infty} - E_{\text{HF, cc-pVDZ}})  + \bar{E}^{\text{sr-PBE}}[n_{\text{HF}}^{\text{cc-pVDZ}}],
\end{equation}

The importance of CBS correction is underscored by the dramatic reduction in mean absolute error: without CBS correction, CCSD/cc-pVDZ yields MAE~=~7.1~kcal/mol and CCSD(T)/cc-pVDZ yields MAE~=~10.2~kcal/mol, both \textit{worse} than DFT (MAE~=~6.0~kcal/mol). With CBS correction, CCSD/CBS achieves MAE~=~1.8~kcal/mol and CCSD(T)/CBS achieves MAE~=~2.2~kcal/mol.

\begin{figure}[ht]
  \centering
  \includegraphics[width=0.95\textwidth]{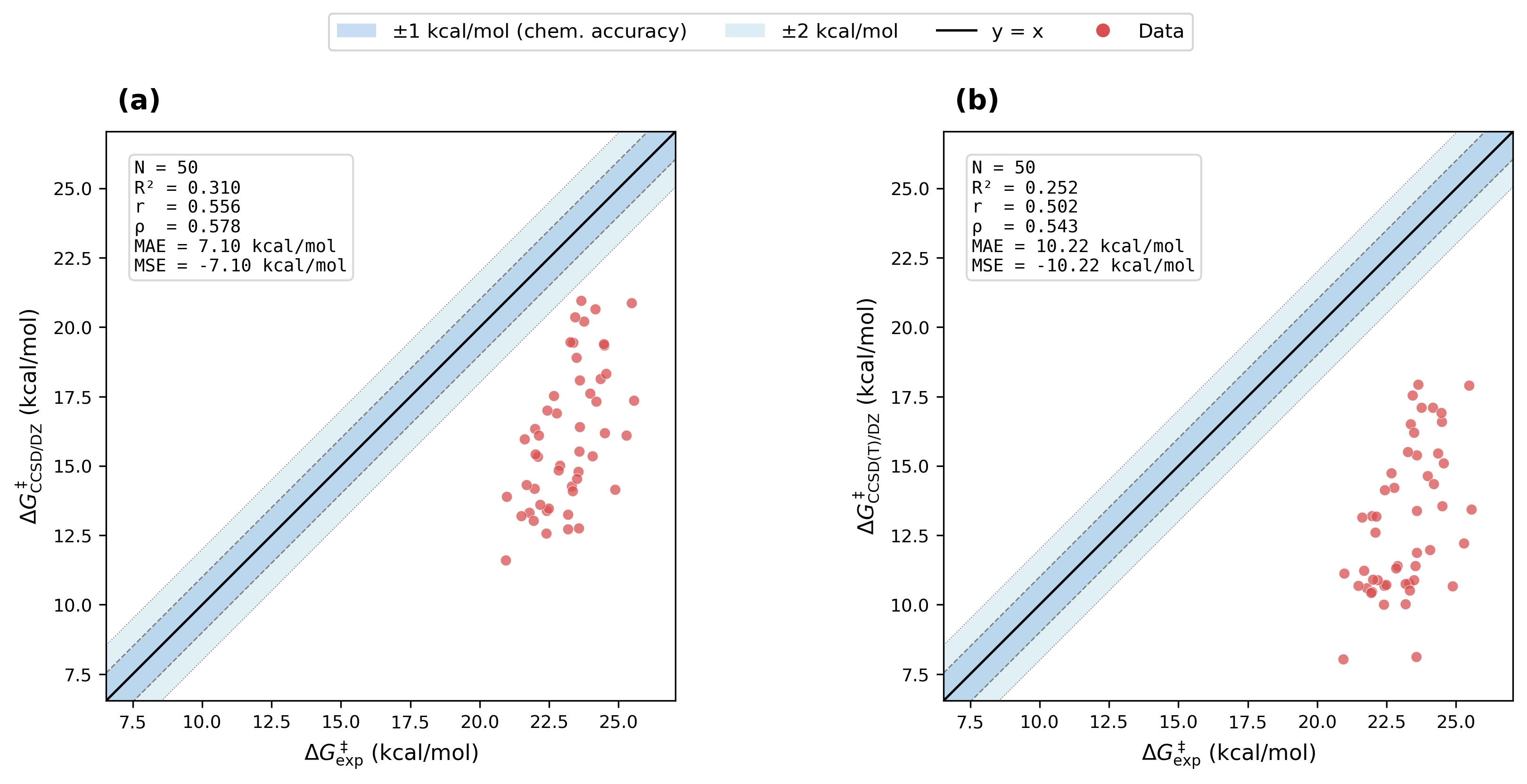}
  \caption{Computed vs.\ experimental $\Delta G^{\ddagger}$ for coupled cluster methods \textit{without} CBS extrapolation. \textbf{(a)}~CCSD/cc-pVDZ (MAE~=~7.10~kcal/mol, $\rho = 0.58$). \textbf{(b)}~CCSD(T)/cc-pVDZ (MAE~=~10.22~kcal/mol, $\rho = 0.54$). Shaded bands indicate $\pm$1~kcal/mol (chemical accuracy, dark) and $\pm$2~kcal/mol (light). Both methods perform worse than DFT (MAE~=~6.0~kcal/mol), underscoring the critical importance of CBS extrapolation.}
  \label{fig:si_ccDZ}
\end{figure}

\Cref{fig:si_ccDZ} presents the correlation between computed and experimental activation free energies for CCSD/DZ and CCSD(T)/DZ \textit{without} CBS correction. Both methods systematically underestimate the experimental barrier (MSE~$= -7.1$ and $-10.2$~kcal/mol, respectively), with all data points falling well below the $y = x$ diagonal. The poor $R^2$ values (0.31 for CCSD/DZ, 0.25 for CCSD(T)/DZ) and Spearman correlations ($\rho = 0.58$ and $0.54$) indicate that basis set incompleteness not only shifts absolute energies but also degrades the \textit{ranking} of warhead reactivities. These results emphasize that running expensive correlated calculations without proper basis set treatment is counterproductive, and CBS correction is essential for meaningful predictions.

\section{DMRG Calculations}
\label{sec:si_dmrg}

\subsection{Active space selection via AVAS}
Active spaces for the DMRG calculations were constructed using the automated valence active space (AVAS) method~\cite{Sayfutyarova2017} as implemented in PySCF~\cite{PySCF}. The AVAS procedure projects the atomic valence orbitals (AOs) of selected atoms onto the molecular orbital space and selects active orbitals based on an overlap threshold. For each compound, the AVAS target atoms included:
\begin{itemize}
  \item All atoms in the reactive warhead moiety (the Michael acceptor double/triple bond and adjacent carbonyl/sulfonyl group).
  \item The thiolate sulfur and its bonded carbon in MeS$^-$.
  \item Atoms in conjugated $\pi$-systems directly connected to the warhead.
\end{itemize}

The AVAS threshold was set to capture all orbitals with overlap $> 0.2$ with the target AO space. This procedure yields chemically intuitive active spaces that encompass the $\sigma/\sigma^*$ and $\pi/\pi^*$ orbitals relevant to the thiol--Michael addition mechanism. The resulting active space sizes are summarized in \cref{tab:avas_details}.

\begin{table}[ht]
  \centering
  \caption{AVAS atomic orbital selections for the DMRG benchmark active spaces. Atom indices refer to the transition state complex geometry. For compound~\textbf{19}, four nested active spaces of increasing size were constructed by progressively including more distant atoms and orbital shells.}
  \label{tab:avas_details}
  \begin{tabular}{@{}lccl@{}}
    \toprule
    Compound & [$N_e$,$N_o$] & Atom types & AVAS target atomic orbitals \\
    \midrule
    \textbf{6}  & [76e,54o]
      & S, C, O, N, F
      & \parbox[t]{8.5cm}{\raggedright S$_0$\,3$s$3$p$3$d$;\;
        C$_{1,5,6,7}$\,2$s$2$p$;\;
        O$_8$\,2$s$2$p$;\;
        N$_9$\,2$s$2$p$;\;
        C$_{10\text{--}15}$\,2$p$;\;
        F$_{16}$\,2$p$} \\[6pt]
    \textbf{18} & [66e,48o]
      & S, C, O, N
      & \parbox[t]{8.5cm}{\raggedright S$_0$\,3$s$3$p$3$d$;\;
        C$_{18,20,21}$\,2$s$2$p$;\;
        O$_{19}$\,2$s$2$p$;\;
        N$_{14}$\,2$s$2$p$;\;
        N$_{7,9}$\,2$p$;\;
        C$_{6,8,10}$\,2$p$} \\[6pt]
    \textbf{19} & [16e,10o]
      & S, C
      & S$_0$\,3$s$3$p$;\;
        C$_{20}$\,2$s$2$p$ \\[4pt]
    \textbf{19} & [36e,25o]
      & S, C, O, N
      & \parbox[t]{8.5cm}{\raggedright S$_0$\,3$s$3$p$3$d$;\;
        C$_{17,19,20}$\,2$s$2$p$;\;
        O$_{18}$\,2$p$;\;
        N$_{14}$\,2$p$} \\[4pt]
    \textbf{19} & [60e,44o]
      & S, C, O, N
      & \parbox[t]{8.5cm}{\raggedright S$_0$\,3$s$3$p$3$d$;\;
        C$_{17,19,20}$\,2$s$2$p$;\;
        O$_{18}$\,2$p$;\;
        N$_{5,6,14}$\,2$p$;\;
        C$_{7,8,9}$\,2$p$} \\[4pt]
    \textbf{19} & [72e,50o]
      & S, C, O, N
      & \parbox[t]{8.5cm}{\raggedright S$_0$\,3$s$3$p$3$d$;\;
        C$_{1,17,19,20}$\,2$s$2$p$;\;
        O$_{18}$\,2$s$2$p$;\;
        N$_{14}$\,2$s$2$p$;\;
        N$_{5,6}$\,2$p$;\;
        C$_{7,8,9}$\,2$p$} \\[6pt]
    \textbf{24} & [84e,59o]
      & S, C, O, N
      & \parbox[t]{8.5cm}{\raggedright S$_0$\,3$s$3$p$3$d$;\;
        C$_{1,19,21,22}$\,2$s$2$p$;\;
        N$_5$\,2$s$2$p$;\;
        O$_{8,15,20}$\,2$p$;\;
        C$_{9\text{--}14}$\,2$p$} \\
    \bottomrule
  \end{tabular}
\end{table}

\subsection{DMRG convergence parameters}
All DMRG calculations were performed with the \textsc{block2} code~\cite{Block2}, interfaced with PySCF. The key parameters were:
\begin{itemize}
  \item \textbf{Bond dimension:} $D = 500$, $1000$, and $1500$ for all calculations. Energies were extrapolated to the $D \to \infty$ limit (see below).
  \item \textbf{Symmetry:} $S_z$ symmetry was employed to reduce the Hilbert space dimension and improve computational efficiency.
  \item \textbf{Basis set:} All DMRG and CAS-CCSD(T) calculations employed the cc-pVTZ basis set, ensuring a consistent basis function for direct comparison of absolute energies between the CAS-DMRG and CAS-CCSD(T).
  \item \textbf{Noise schedule:} A standard noise schedule was applied during the first 8 sweeps ($\epsilon = [10^{-3}, 10^{-4}, 10^{-5}, 0]$) to prevent trapping in local minima, followed by noiseless sweeps for final convergence.
\end{itemize}

\subsection*{Extrapolated Energies and Fitting Parameters}

To estimate the complete basis (infinite bond dimension) limit, the energies were extrapolated
using the logarithmic Gaussian model introduced by Zhai et al.~\cite{Zhai2025_logD}:
\begin{equation}
    E(D) = E_\infty + A \exp\bigl[-\kappa (\ln D)^2\bigr]
\end{equation}
where $E_\infty$ is the extrapolated energy at the infinite bond dimension limit,
and $A$ and $\kappa$ are fitting parameters determined by nonlinear least-squares
regression (Levenberg--Marquardt algorithm). This functional form exploits the
empirically observed linear relationship between $\ln|E(D) - E_\infty|$ and
$(\ln D)^2$ in the large-$D$ regime, providing more reliable extrapolations
than power-law models for strongly correlated systems.

\begin{figure}[ht]
  \centering
  \includegraphics[width=0.95\textwidth]{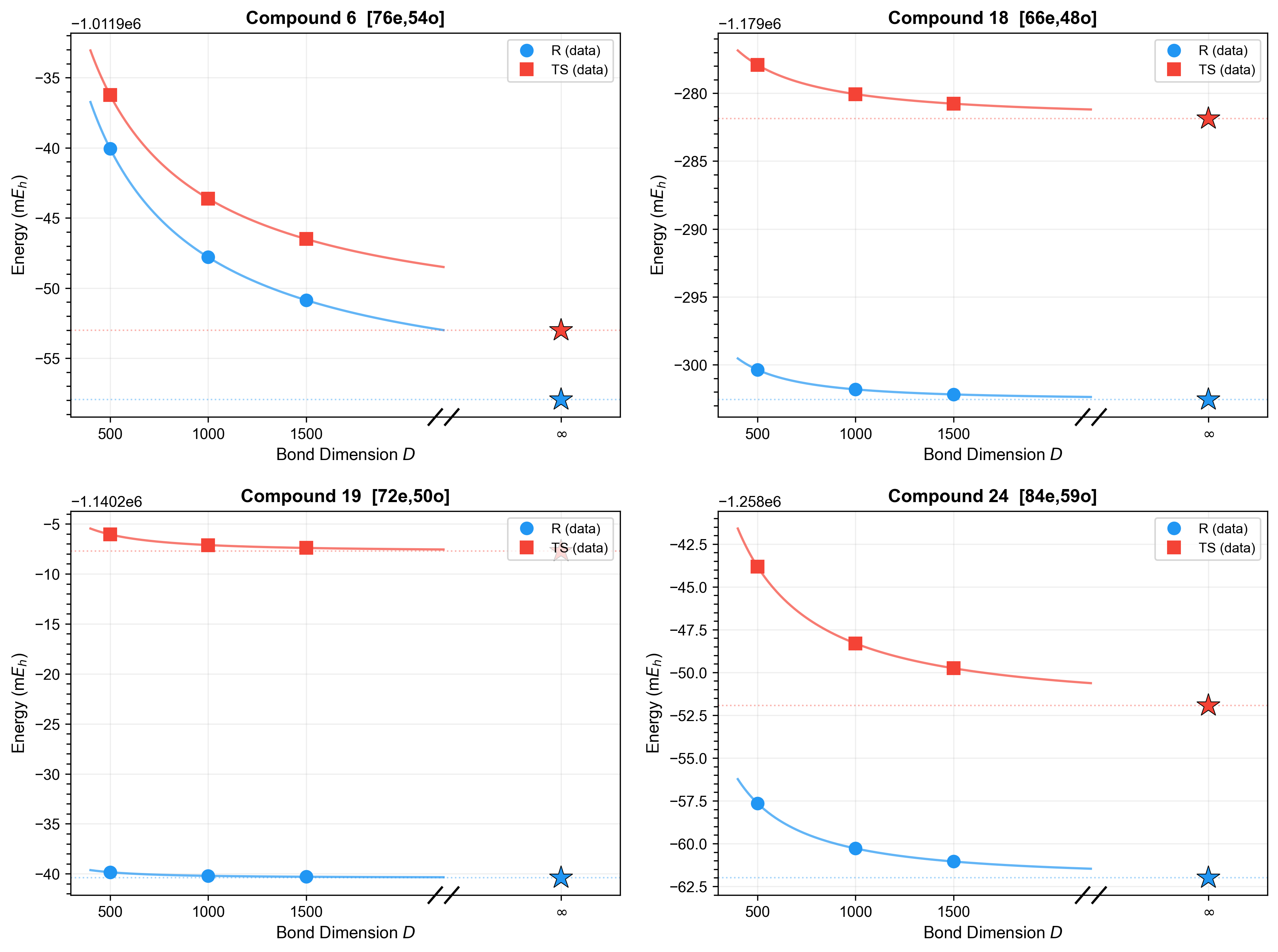}
  \caption{DMRG energy convergence with bond dimension $D$ for the four benchmark compounds. Blue circles: reactant; red squares: transition state. Solid curves show the logarithmic Gaussian fit $E(D) = E_\infty + A\exp[-\kappa(\ln D)^2]$~\cite{Zhai2025_logD}, and star symbols at $D = \infty$ indicate the extrapolated energies. Horizontal dotted lines mark $E_\infty$ for visual reference.}
  \label{fig:si_dmrg_fit}
\end{figure}

\Cref{fig:si_dmrg_fit} shows the DMRG energies as a function of bond dimension together with the logarithmic Gaussian extrapolation fits and the estimated $E_\infty$ values. The rate of convergence varies significantly across compounds:
\begin{itemize}
  \item \textbf{Compound 19} converges most rapidly, with a residual of only 0.10~m$E_h$ (R) and 0.32~m$E_h$ (TS) at $D = 1500$ relative to $E_\infty$.
  \item \textbf{Compound 18} also converges quickly (0.39~m$E_h$ at R, 1.08~m$E_h$ at TS).
  \item \textbf{Compound 24} shows intermediate convergence (0.94~m$E_h$ at R, 2.18~m$E_h$ at TS).
  \item \textbf{Compound 6} converges most slowly (7.09~m$E_h$ at R, 6.51~m$E_h$ at TS). This slower convergence correlates with the larger active space [76e,54o] and enhanced near-degeneracy effects in this compound.
\end{itemize}

\begin{figure}[ht]
  \centering
  \includegraphics[width=0.95\textwidth]{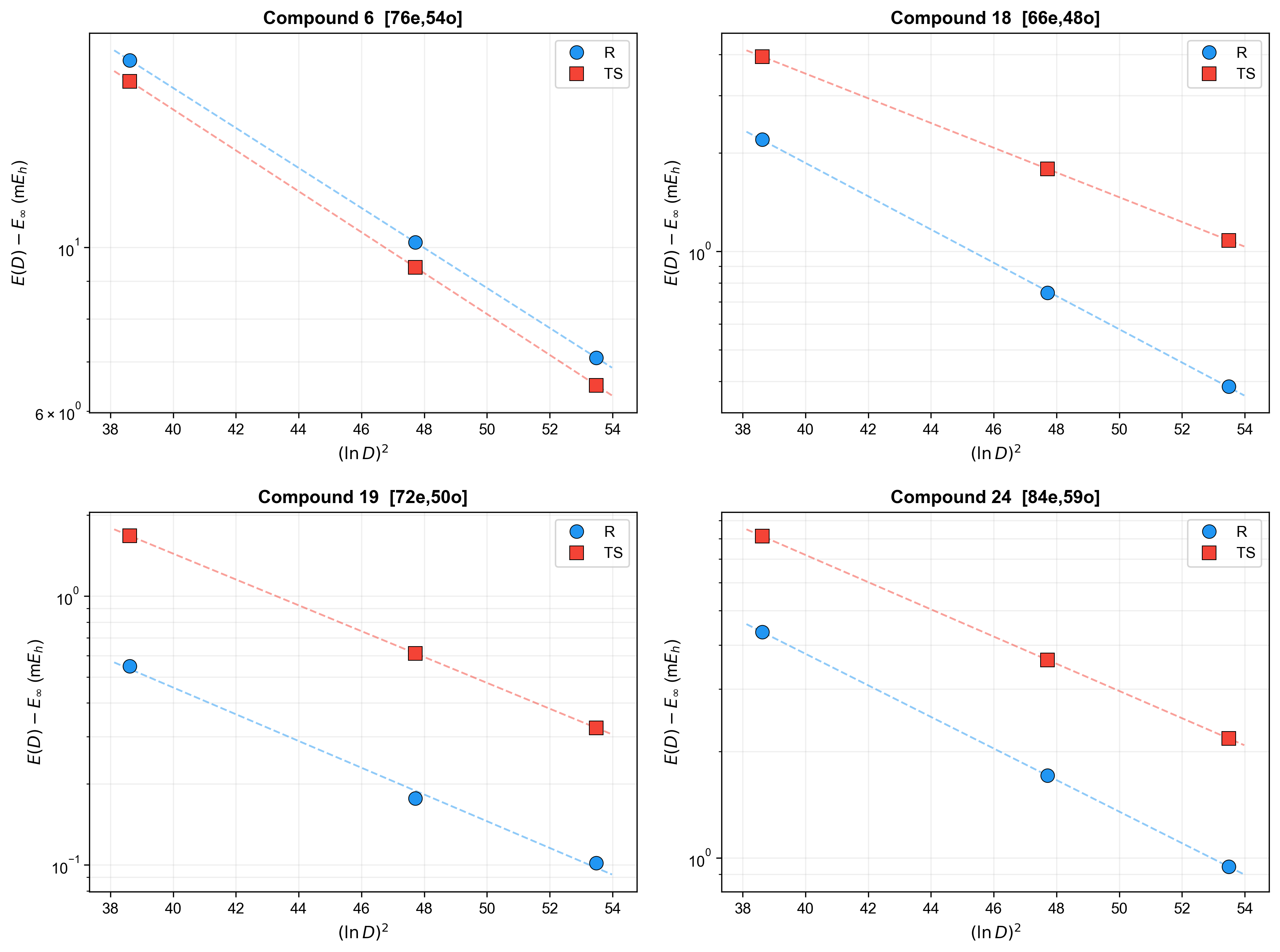}
  \caption{DMRG convergence error $E(D) - E_\infty$ (in mHartree) plotted against $(\ln D)^2$ for the four benchmark compounds. The near-linear behavior on this scale validates the logarithmic Gaussian extrapolation model~\cite{Zhai2025_logD}. Compound~\textbf{6} shows the largest residual errors at finite $D$, consistent with its slower convergence due to enhanced near-degeneracy. Note that the y axis is plotted on a logarithmic scale, on which the exponential convergence $E(D) - E_\infty \propto \exp[-\kappa(\ln D)^2]$ appears linear.}
  \label{fig:si_dmrg_error}
\end{figure}

\Cref{fig:si_dmrg_error} displays the convergence error $E(D) - E_\infty$ as a function of $(\ln D)^2$, confirming the expected linear relationship in logarithmic space that underpins the extrapolation model. Importantly, for all compounds the residual errors at $D = 1500$ are small compared to the energy differences between CC and DMRG (5--7~kcal/mol for CCSD), ensuring that the extrapolated values provide a well-defined reference for quantifying coupled cluster errors.

The impact of extrapolation on barrier heights is summarized in \cref{tab:dmrg_barriers}. The $D \to \infty$ correction shifts barriers by $-0.77$ to $+0.37$~kcal/mol relative to $D = 1500$, with the largest correction for compound~\textbf{24} where reactant and transition state converge at different rates.

\begin{table}[h!]
\centering
\caption{DMRG energies at finite bond dimensions and extrapolated energies at the
$D \to \infty$ limit using the logarithmic Gaussian model. $\Delta E$ is the difference $E_\infty - E(D{=}1500)$ in m$E_\text{h}$.}
\label{tab:dmrg_extrapolation}
\smallskip
\begin{tabular}{@{}lS[table-format=-4.10]S[table-format=-4.10]S[table-format=-4.10]S[table-format=-4.10]S[table-format=-2.4]@{}}
\toprule
{Compound} & {$E(D{=}500)$} & {$E(D{=}1000)$} & {$E(D{=}1500)$} & {$E_\infty$} & {$\Delta E$ (m$E_\text{h}$)} \\
\midrule
6R & -1011.9400478074 & -1011.9477959592 & -1011.9508622160 & -1011.9579516644 & -7.0894 \\
6TS & -1011.9362352873 & -1011.9436141413 & -1011.9465029854 & -1011.9530082882 & -6.5053 \\
18R & -1179.3003593868 & -1179.3018102516 & -1179.3021716805 & -1179.3025578773 & -0.3862 \\
18TS & -1179.2779105295 & -1179.2800693651 & -1179.2807741498 & -1179.2818551415 & -1.0810 \\
19R & -1140.2398410887 & -1140.2402127699 & -1140.2402881896 & -1140.2403895962 & -0.1014 \\
19TS & -1140.2060538906 & -1140.2071175570 & -1140.2074061204 & -1140.2077293585 & -0.3232 \\
24R & -1258.0576391092 & -1258.0602827647 & -1258.0610468511 & -1258.0619917839 & -0.9449 \\
24TS & -1258.0438105261 & -1258.0483058129 & -1258.0497574524 & -1258.0519347630 & -2.1773 \\
\bottomrule
\end{tabular}
\end{table}

\begin{table}[h!]
\centering
\caption{Fitting parameters for the logarithmic Gaussian extrapolation $E(D) = E_\infty + A \exp[-\kappa (\ln D)^2]$~\cite{Zhai2025_logD}.}
\label{tab:dmrg_fit_params}
\smallskip
\begin{tabular}{@{}lS[table-format=1.6]S[table-format=1.6]@{}}
\toprule
{Compound} & {$A$ (Ha)} & {$\kappa$} \\
\midrule
6R & 0.198833 & 0.062335 \\
6TS & 0.196592 & 0.063731 \\
18R & 0.202183 & 0.117164 \\
18TS & 0.114014 & 0.087103 \\
19R & 0.044648 & 0.114561 \\
19TS & 0.120564 & 0.110721 \\
24R & 0.230471 & 0.102776 \\
24TS & 0.248816 & 0.088600 \\
\bottomrule
\end{tabular}
\end{table}

\subsection*{Barrier Heights}

\begin{table}[h!]
\centering
\caption{Reaction barrier heights ($\Delta E^\ddagger = E_\text{TS} - E_\text{R}$)
computed at $D = 1500$ and extrapolated to the $D \to \infty$ limit.
All values in kcal/mol.}
\label{tab:dmrg_barriers}
\smallskip
\begin{tabular}{@{}lS[table-format=2.2]S[table-format=2.2]S[table-format=-1.2]@{}}
\toprule
{Compound} & {$\Delta E^\ddagger(D{=}1500)$} & {$\Delta E^\ddagger(D{\to}\infty)$} & {$\Delta\Delta E^\ddagger$} \\
 & {(kcal/mol)} & {(kcal/mol)} & {(kcal/mol)} \\
\midrule
6 & 2.74 & 3.10 & 0.37 \\
18 & 13.43 & 12.99 & -0.44 \\
19 & 20.63 & 20.49 & -0.14 \\
24 & 7.08 & 6.31 & -0.77 \\
\bottomrule
\end{tabular}
\end{table}

\subsection{Active space convergence for compound 19}
To validate that the DMRG energies are converged with respect to the active space size, compound~\textbf{19} was computed at four systematically expanded active spaces: [16e,10o], [36e,25o], [60e,44o], and [72e,50o]. The signed error between coupled cluster and DMRG ($E_{\mathrm{CC}} - E_{\dmrg}$) increases monotonically with active space size, indicating that larger active spaces capture progressively more correlation energy. However, the \textit{barrier} error ($\Delta E^{\ddagger}_{\ccsd} - \Delta E^{\ddagger}_{\dmrg}$) remains remarkably stable across all active spaces ($< 0.4$~kcal/mol for CCSD, $< 0.25$~kcal/mol for CCSD(T)), confirming that the error cancellation between reactant and transition state is a robust feature of the electronic structure, not an artifact of a particular active space choice.

\section{Frontier Molecular Orbitals}
\label{sec:si_orbitals}

\begin{figure}[ht]
  \centering
  \includegraphics[width=0.95\textwidth]{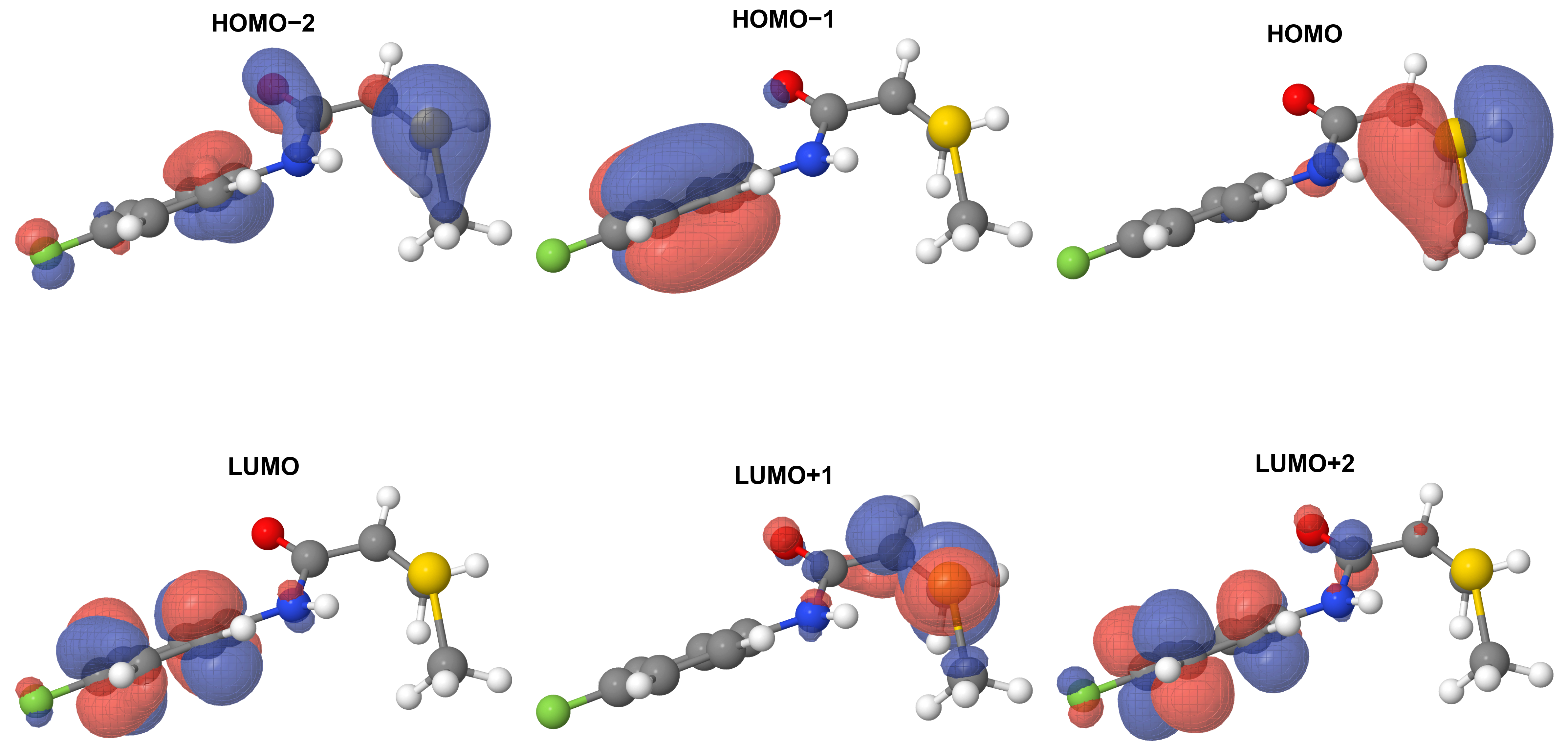}
  \caption{Frontier molecular orbitals (HOMO$-$2 through LUMO$+$2) for compound~\textbf{6} at the transition state geometry. The LUMO shows significant delocalization into the conjugated chloroaryl ring, correlating with the larger absolute CC errors observed for this compound.}
  \label{fig:si_orbitals_6}
\end{figure}

\begin{figure}[ht]
  \centering
  \includegraphics[width=0.95\textwidth]{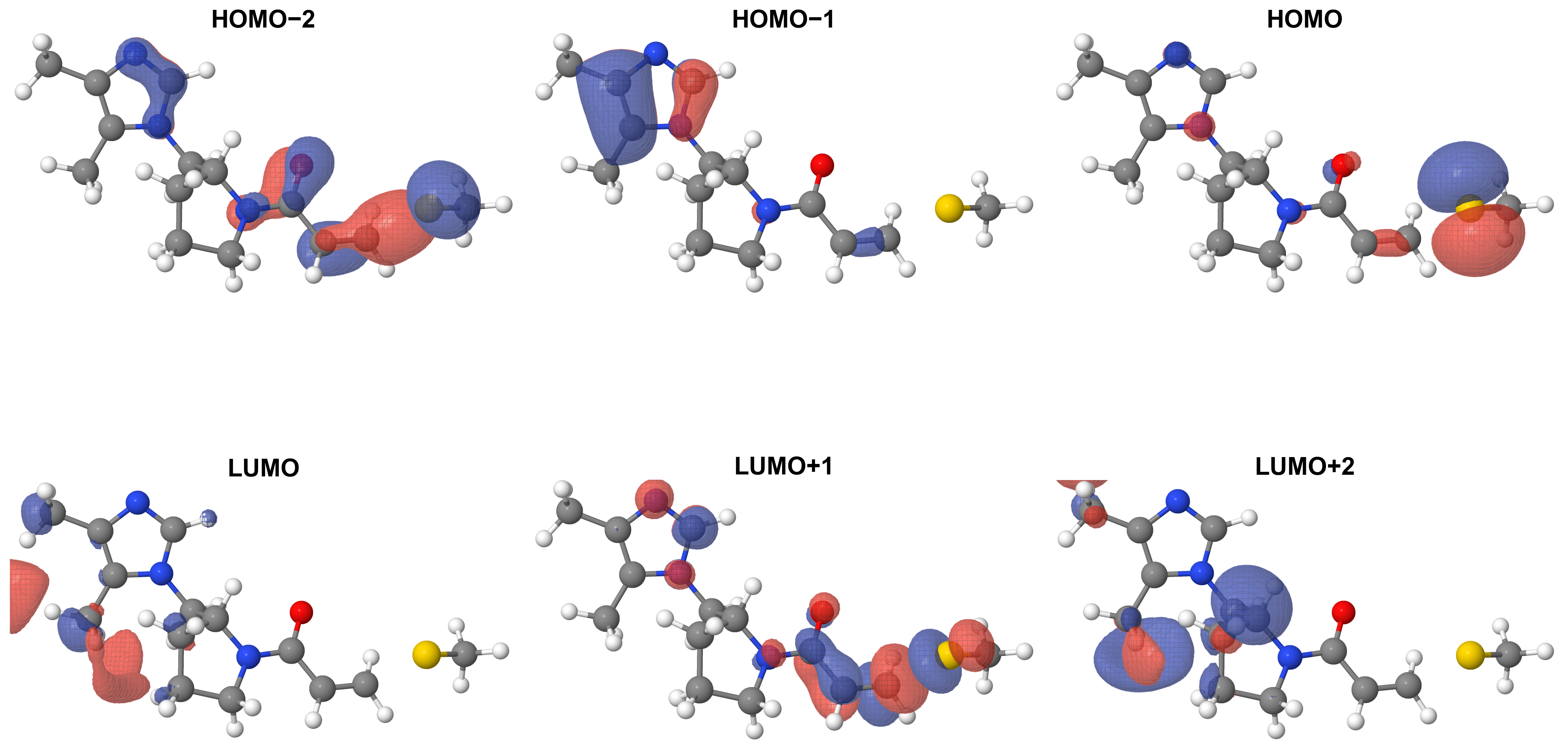}
  \caption{Frontier molecular orbitals (HOMO$-$2 through LUMO$+$2) for compound~\textbf{18} at the transition state geometry.}
  \label{fig:si_orbitals_18}
\end{figure}

\begin{figure}[ht]
  \centering
  \includegraphics[width=0.95\textwidth]{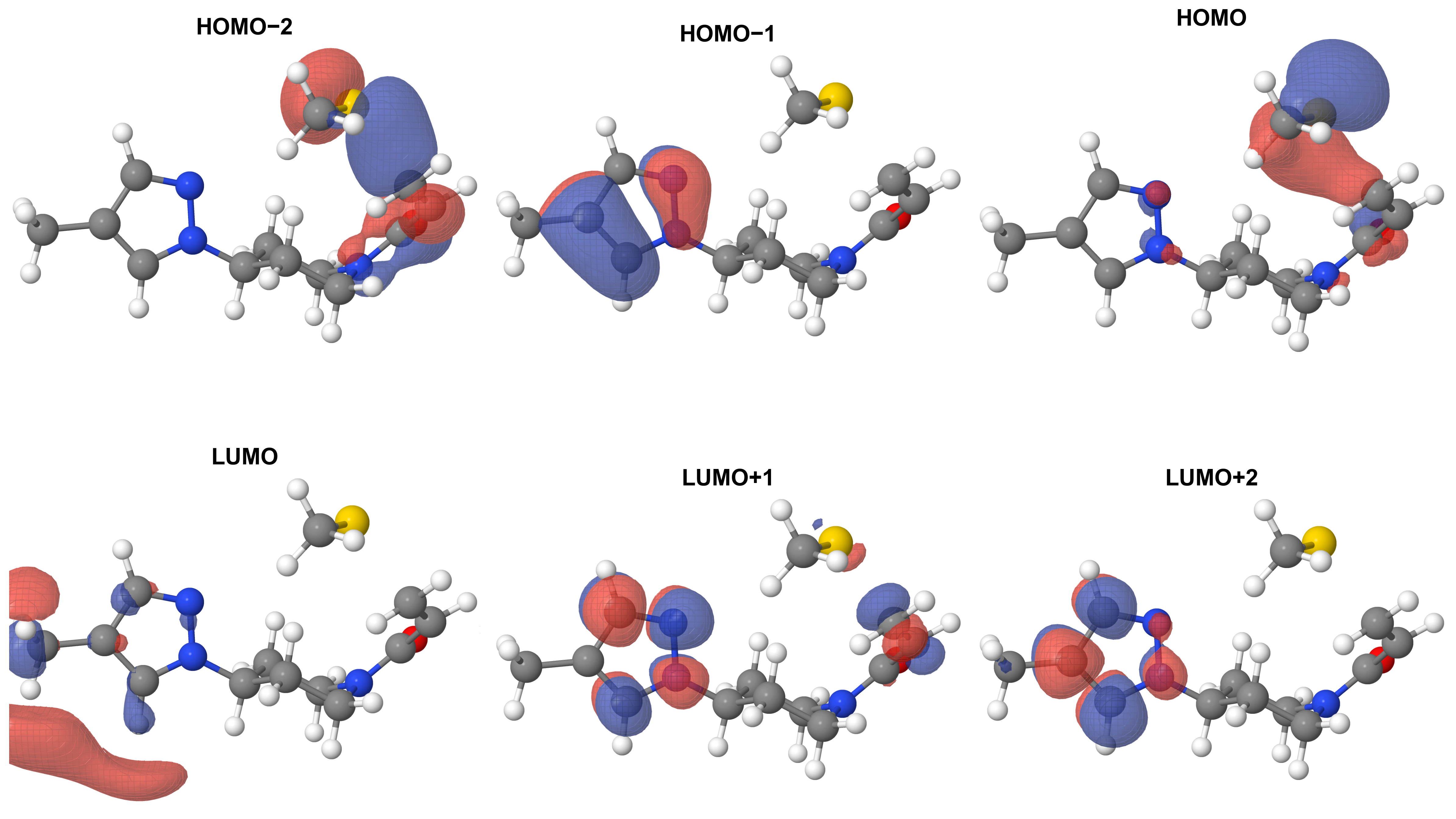}
  \caption{Frontier molecular orbitals (HOMO$-$2 through LUMO$+$2) for compound~\textbf{19} at the transition state geometry. The relatively localized LUMO on the acrylamide warhead is consistent with the near-perfect error cancellation observed across all active spaces for this compound.}
  \label{fig:si_orbitals_19}
\end{figure}

\begin{figure}[ht]
  \centering
  \includegraphics[width=0.95\textwidth]{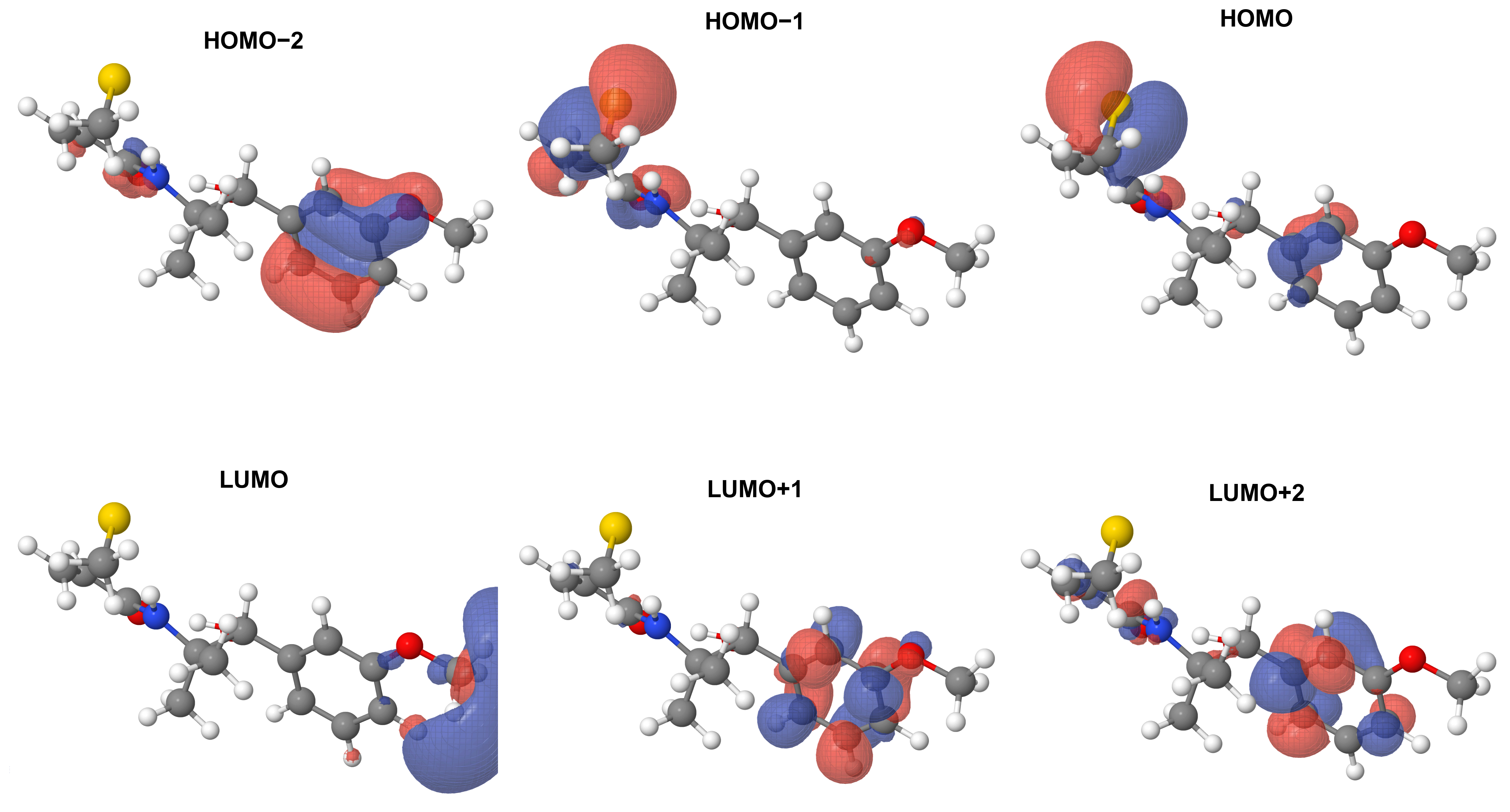}
  \caption{Frontier molecular orbitals (HOMO$-$2 through LUMO$+$2) for compound~\textbf{24} at the transition state geometry.}
  \label{fig:si_orbitals_24}
\end{figure}

\Cref{fig:si_orbitals_6,fig:si_orbitals_18,fig:si_orbitals_19,fig:si_orbitals_24} present the complete set of frontier molecular orbitals (HOMO$-$2 through LUMO$+$2) for the four DMRG-benchmarked compounds at their transition state geometries. These orbitals were obtained from the AVAS-selected active spaces and rendered from Molden files generated by PySCF. Orbital phases are indicated by blue (positive) and red (negative) lobes; the isosurface value is 0.04~a.u.\ throughout.

The orbital character provides insight into the electronic structure changes accompanying the thiol--Michael addition:
\begin{itemize}
  \item The HOMO is consistently dominated by the thiolate sulfur lone pair across all four compounds, confirming the nucleophilic character of this orbital.
  \item The LUMO shows varying degrees of delocalization depending on the warhead scaffold. In compound~\textbf{6}, the LUMO extends into the conjugated aryl ring; in compound~\textbf{19}, it is more localized on the acrylamide C=C bond.
  \item The deeper occupied orbitals (HOMO$-$1, HOMO$-$2) typically involve $\pi$-bonding combinations of the warhead and, in some cases, the heterocyclic fragments.
  \item The higher virtual orbitals (LUMO$+$1, LUMO$+$2) show $\pi^*$ character that extends into the molecular periphery, particularly for compounds with aromatic substituents.
\end{itemize}

\FloatBarrier

\section{The A-SCORE Composite Scheme: Detailed Derivation}
\label{sec:si_ascore}

The \ascore{} (Additive--Subtractive COmposite Reaction Energy) framework decomposes the reaction free energy into contributions that can be independently computed at different levels of theory. Here we provide the full derivation and discuss the physical motivation for each term.

\subsection{Decomposition of the reaction energy}
Consider the bimolecular reaction $A + B \to AB$, where $A$ is the warhead, $B$ is the thiolate nucleophile (MeS$^-$), and $AB$ is the transition state complex. The exact electronic energy difference can be written as:
\begin{equation}
  \Delta E^{\ddagger}_{\mathrm{exact}} = E_{\mathrm{exact}}^{AB} - E_{\mathrm{exact}}^{A} - E_{\mathrm{exact}}^{B}
\end{equation}

In practice, no method provides $E_{\mathrm{exact}}$ for molecules of this size. The \ascore{} scheme approximates this by combining the strengths of three levels of theory:

\begin{equation}
\begin{split}
  \Delta G^{A+B \to AB} \approx\; 
  & \underbrace{(E_{\mathrm{CC}}^{AB} - E_{\mathrm{CC}}^{A\cdots B})}_{\text{CC baseline}} \\
  & + \underbrace{(E_{CBS}^{AB} - E_{CBS}^{A} - E_{CBS}^{B})}_{\text{Complete Basis Set correction}}\\
  & + \underbrace{(E_{\casdmrg}^{AB} - E_{\mathrm{CAS\textrm{-}CC}}^{AB}) - (E_{\casdmrg}^{A\cdots B} - E_{\mathrm{CAS\textrm{-}CC}}^{A\cdots B})}_{\text{Active-space correction (FTQC target)}} \\
  & + \underbrace{(G_{\dft,T}^{AB} - G_{\dft,T}^{A} - G_{\dft,T}^{B})}_{\text{Solvation + Thermal + Entropy}}
\end{split}
\label{eq:si_ascore}
\end{equation}

\subsection{Physical interpretation of each term}

\textbf{Terms 1 \& 2 (CC baseline):} Coupled cluster at the CBS limit captures the majority of dynamic electron correlation. For reaction \textit{barriers}, the error cancellation between reactant and transition state reduces the residual to $\leq 0.60$~kcal/mol (CCSD) and $\leq 0.29$~kcal/mol (CCSD(T)).

\textbf{Term 3 (Active-space correction):} This term quantifies the static (multireference) correlation energy missed by coupled cluster within the active space. It is computed as the difference between the DMRG energy and the coupled cluster energy restricted to the same active space. On current hardware, this term is evaluated classically via DMRG; on FTQC hardware, it would be obtained from quantum phase estimation (QPE). The active-space correction is typically small for barriers ($< 0.60$~kcal/mol) but can be significant for absolute energies (up to 7~kcal/mol)

\textbf{Term 4 (Thermal/solvation):} This term captures solvation free energies (via SMD implicit solvation), vibrational zero-point energies, thermal enthalpic contributions, and entropic effects. These contributions are well-described by DFT and do not require quantum resources.

\subsection{Connection to quantum phase estimation}

The active-space correction (Term 3) maps directly onto quantum phase estimation (QPE) circuits:
\begin{itemize}
    \item The active space orbitals define the system register: an $[N_e,N_o]$ active space requires $2N_o$ qubits under Jordan--Wigner encoding, before accounting for symmetry reductions and additional ancillary registers.
    \item QPE estimates the ground-state energy within the active space to a prescribed precision, replacing the DMRG evaluation while retaining the classical CAS-CC contribution to the composite correction.
    \item Our DMRG convergence study on compound 19 indicates that the correction to the reaction barrier is relatively insensitive to further expansion of the active space beyond [36e,25o].
\end{itemize}

\section{Benchmark Dataset}
\label{sec:si_dataset}

\Cref{tab:si_dataset} provides the complete benchmark dataset of 50 covalent warheads, including compound identifiers, experimental GSH half-lives, warhead class, and computed activation free energies at all levels of theory.

{\small
\setlength{\LTcapwidth}{\linewidth}
\begin{longtable}{@{}clccccccc@{}}
  \caption{Complete benchmark dataset. All activation free energies ($\Delta G^{\ddagger}$) are in kcal/mol and include DFT thermal and solvation corrections.}
  \label{tab:si_dataset} \\
  \toprule
  ID & Class & $t_{1/2}$ (min) & $\Delta G^{\ddagger}_{\mathrm{exp}}$ & $\Delta G^{\ddagger}_{\dft}$ & $\Delta G^{\ddagger}_{\ccsd}$ & $\Delta G^{\ddagger}_{\ccsdt}$ & $\Delta G^{\ddagger}_{\ccsd/\cbs}$ & $\Delta G^{\ddagger}_{\ccsdt/\cbs}$ \\
  \midrule
  \endfirsthead
  \multicolumn{9}{l}{\textit{Table~S2 continued}} \\
  \toprule
  ID & Class & $t_{1/2}$ (min) & $\Delta G^{\ddagger}_{\mathrm{exp}}$ & $\Delta G^{\ddagger}_{\dft}$ & $\Delta G^{\ddagger}_{\ccsd}$ & $\Delta G^{\ddagger}_{\ccsdt}$ & $\Delta G^{\ddagger}_{\ccsd/\cbs}$ & $\Delta G^{\ddagger}_{\ccsdt/\cbs}$ \\
  \midrule
  \endhead
  \bottomrule
  \endfoot
  1 & Acrylamide & 252 & 23.37 & 20.23 & 19.45 & 16.52 & 24.73 & 21.79 \\
  2 & Vinyl sulfonamide & 17.5 & 21.79 & 15.15 & 13.32 & 10.61 & 20.14 & 17.42 \\
  3 & Acrylamide & 400 & 23.64 & 21.69 & 20.97 & 17.94 & 25.85 & 22.82 \\
  4 & Propiolamide & 24.1 & 21.98 & 17.44 & 16.34 & 13.19 & 21.86 & 18.71 \\
  5 & Acrylamide & 816 & 24.06 & 16.26 & 15.35 & 11.98 & 21.68 & 18.30 \\
  6 & Acrylamide & 323 & 23.31 & 14.98 & 14.26 & 10.77 & 20.85 & 17.36 \\
  7 & Acrylamide & 2940 & 24.35 & 18.86 & 18.13 & 15.45 & 23.10 & 20.42 \\
  8 & Acrylamide & 436 & 23.48 & 19.49 & 18.90 & 16.20 & 23.58 & 20.88 \\
  9 & Acrylamide & 299 & 22.88 & 16.03 & 15.02 & 11.40 & 21.51 & 17.89 \\
  10 & Acrylamide & 428 & 23.59 & 16.36 & 15.53 & 11.88 & 22.08 & 18.43 \\
  11 & Acrylamide & 524 & 23.54 & 15.80 & 14.80 & 11.40 & 21.29 & 17.89 \\
  12 & Acrylamide & 37.2 & 22.13 & 16.58 & 16.11 & 13.19 & 21.00 & 18.07 \\
  13 & Acrylamide & 145 & 22.83 & 15.48 & 14.85 & 11.32 & 21.31 & 17.78 \\
  14 & Acrylamide & 361 & 23.49 & 15.88 & 14.54 & 10.90 & 21.19 & 17.55 \\
  15 & Acrylamide & 22 & 21.62 & 16.37 & 15.97 & 13.15 & 20.64 & 17.83 \\
  16 & Acrylamide & 32.9 & 21.97 & 14.49 & 14.18 & 10.47 & 20.22 & 16.51 \\
  17 & Acrylamide & 1640 & 24.48 & 20.23 & 19.35 & 16.60 & 24.46 & 21.72 \\
  18 & Acrylamide & 1700 & 24.50 & 17.47 & 16.19 & 13.56 & 21.21 & 18.59 \\
  19 & Acrylamide & 949 & 24.15 & 22.54 & 20.65 & 17.11 & 27.41 & 23.87 \\
  20 & Acrylamide & 367 & 23.59 & 18.89 & 18.09 & 15.39 & 23.00 & 20.31 \\
  21 & Acrylamide & 691 & 23.97 & 18.66 & 17.61 & 14.65 & 22.89 & 19.93 \\
  22 & Acrylamide & 90.8 & 22.76 & 17.93 & 16.90 & 14.21 & 21.90 & 19.21 \\
  23 & Acrylamide & 352 & 23.57 & 14.69 & 12.77 & 8.13 & 20.84 & 16.20 \\
  24 & Acrylamide & 3160 & 24.87 & 15.48 & 14.15 & 10.66 & 20.81 & 17.32 \\
  25 & Vinyl sulfonamide & 49 & 22.40 & 14.38 & 12.56 & 10.02 & 19.10 & 16.56 \\
  26 & Vinyl sulfonamide & 28.7 & 22.08 & 14.91 & 15.35 & 12.60 & 20.65 & 17.91 \\
  27 & Vinyl sulfonamide & 181 & 23.17 & 14.79 & 12.72 & 10.02 & 20.11 & 17.40 \\
  28 & Vinyl sulfonamide & 22.2 & 21.93 & 13.11 & 13.04 & 10.44 & 18.46 & 15.86 \\
  29 & Propiolamide & 14.8 & 21.69 & 14.08 & 14.31 & 11.24 & 19.31 & 16.24 \\
  30 & Vinyl sulfonamide & 10.5 & 21.49 & 13.69 & 13.20 & 10.68 & 19.01 & 16.49 \\
  31 & Vinyl sulfonamide & 49.5 & 22.40 & 14.41 & 13.38 & 10.69 & 19.73 & 17.04 \\
  32 & Vinyl sulfonamide & 55.7 & 22.47 & 15.78 & 13.47 & 10.72 & 20.55 & 17.81 \\
  33 & Vinyl sulfonamide & 180 & 23.17 & 14.53 & 13.26 & 10.76 & 20.03 & 17.54 \\
  34 & Propiolamide & 77.4 & 22.67 & 18.39 & 17.53 & 14.75 & 22.30 & 19.52 \\
  35 & Vinyl sulfonamide & 33.3 & 22.17 & 15.76 & 13.61 & 10.88 & 20.73 & 18.00 \\
  36 & Acrylamide & 4.09 & 20.93 & 12.43 & 11.61 & 8.04 & 18.07 & 14.50 \\
  37 & Acrylamide & 4.38 & 20.97 & 14.34 & 13.90 & 11.13 & 18.75 & 15.98 \\
  38 & Acrylamide & 211.2 & 23.26 & 20.66 & 19.46 & 15.51 & 26.46 & 22.51 \\
  39 & Acrylamide & 25.2 & 22.00 & 16.94 & 15.42 & 10.90 & 22.85 & 18.33 \\
  40 & Acrylamide & 1020 & 24.19 & 17.80 & 17.33 & 14.36 & 23.08 & 20.11 \\
  41 & Acrylamide & 1500 & 24.47 & 19.68 & 19.40 & 16.91 & 24.08 & 21.60 \\
  42 & Acrylamide & 1980 & 24.55 & 20.88 & 18.33 & 15.11 & 25.54 & 22.32 \\
  43 & Acrylamide & 480 & 23.76 & 20.83 & 20.22 & 17.11 & 26.09 & 22.98 \\
  44 & Acrylamide & 4620 & 25.28 & 18.11 & 16.11 & 12.21 & 23.10 & 19.21 \\
  45 & Acrylamide & 114 & 23.59 & 18.15 & 16.42 & 13.38 & 22.11 & 19.07 \\
  46 & Acrylamide & 8640 & 25.46 & 22.74 & 20.88 & 17.91 & 26.49 & 23.52 \\
  47 & Acrylamide & 10000 & 25.55 & 19.60 & 17.36 & 13.43 & 24.30 & 20.37 \\
  48 & Vinyl sulfonamide & 283 & 23.44 & 20.94 & 20.37 & 17.54 & 25.51 & 22.68 \\
  49 & Propiolamide & 52 & 22.43 & 17.83 & 17.00 & 14.13 & 21.81 & 18.94 \\
  50 & Acrylamide & 239 & 23.34 & 15.81 & 14.09 & 10.52 & 21.96 & 18.39 \\
\end{longtable}
}

\section{Error Cancellation Analysis}
\label{sec:si_error_cancel}

The error cancellation between reactant and transition state is a central finding of this work. Here we provide a detailed decomposition for each DMRG-benchmarked compound.

\subsection{Quantitative error decomposition}
For each compound, the signed error $\delta = E_{\mathrm{CC}} - E_{\dmrg}$ is computed separately for the reactant ($\delta_R$) and transition state ($\delta_{TS}$). The barrier error is then:
\begin{equation}
  \Delta\delta^{\ddagger} = \delta_{TS} - \delta_R = (\Delta E^{\ddagger}_{\mathrm{CC}} - \Delta E^{\ddagger}_{\dmrg})
\end{equation}

\begin{table}[ht]
  \centering
  \caption{Decomposition of coupled cluster errors (kcal/mol) relative to DMRG for each benchmarked compound at the largest active space.}
  \label{tab:error_decomp}
  \begin{tabular}{@{}lcccccc@{}}
    \toprule
    & \multicolumn{3}{c}{CCSD} & \multicolumn{3}{c}{CCSD(T)} \\
    \cmidrule(lr){2-4} \cmidrule(lr){5-7}
    Compound & $\delta_R$ & $\delta_{TS}$ & $\Delta\delta^{\ddagger}$ & $\delta_R$ & $\delta_{TS}$ & $\Delta\delta^{\ddagger}$ \\
    \midrule
    \textbf{6}  & $6.3$  & $6.9$  & $0.60$ & $1.9$ & $2.2$ & $0.29$ \\
    \textbf{18} & $4.7$  & $5.1$  & $0.37$ & $1.0$ & $1.2$ & $0.19$ \\
    \textbf{19} & $5.1$  & $5.5$  & $0.34$ & $1.2$ & $1.4$ & $0.21$ \\
    \textbf{24} & $5.3$  & $5.5$  & $0.22$ & $1.2$ & $1.3$ & $0.15$ \\
    \bottomrule
  \end{tabular}
\end{table}

The key observation is that $|\Delta\delta^{\ddagger}| \leq 0.60$~kcal/mol for CCSD and $\leq 0.29$~kcal/mol for CCSD(T), despite individual $\delta_R$ and $\delta_{TS}$ values reaching up to 7~kcal/mol. This systematic cancellation validates the use of CC barriers as a reliable baseline in the \ascore{} composite scheme.

\subsection{Origin of error cancellation}
The near-perfect cancellation arises because the electronic structure at the reactant and transition state geometries shares a common feature: the dominant electronic configuration is qualitatively similar at both points on the potential energy surface. The thiol--Michael addition proceeds through a concerted mechanism in which the C--S bond forms while the C=C double bond elongates, but the overall electronic structure remains predominantly single-reference throughout the reaction coordinate. The correlation energy missed by coupled cluster is therefore similar in magnitude at both geometries, leading to cancellation in the barrier.

Compound~\textbf{6} represents a partial exception to this pattern: the extensive $\pi$-delocalization between the warhead and the chloroaryl ring introduces additional near-degeneracy effects that couple differently to the perturbative triples correction at the two geometries. This results in the largest error in absolute energies, although the barrier error still falls within chemical accuracy due to error cancellation.

\section{Multireference Diagnostic: $Z_{s(1)}$ Across Compounds}
\label{sec:si_mrd_diagnostic}

\begin{figure}[ht]
  \centering
  \includegraphics[width=0.85\textwidth]{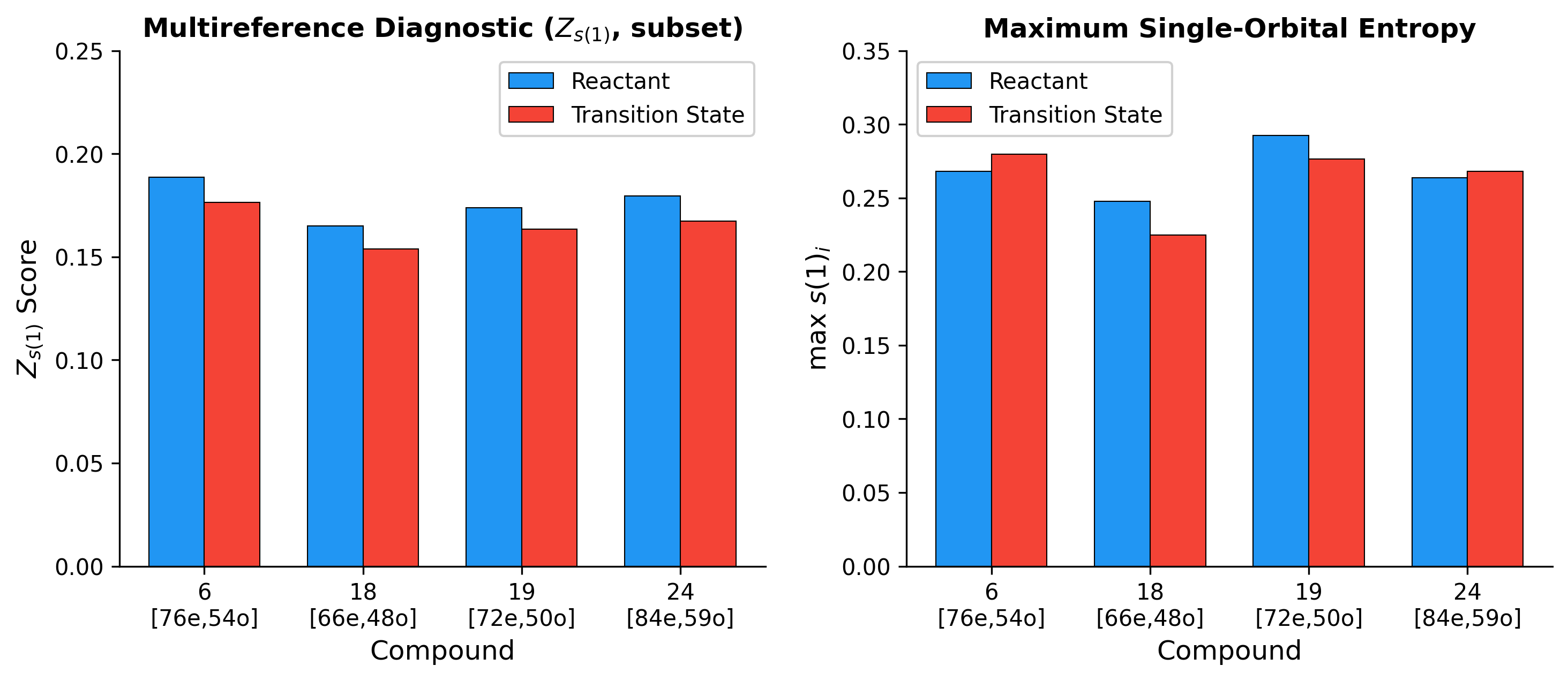}
  \caption{Multireference diagnostic $Z_{s(1)}$ (mean single-orbital entropy) for the four DMRG-benchmarked compounds at their transition-state geometries. The dashed line indicates the proposed multireference threshold of $Z_{s(1)} = 0.15$~\cite{Stein2016_JCTC_autosel}. All compounds fall in the borderline regime, with compound~\textbf{6} showing the strongest multireference character, consistent with its larger absolute coupled cluster errors.}
  \label{fig:si_mrd_zs1}
\end{figure}

To complement the frontier orbital analysis in the main text, \cref{fig:si_mrd_zs1} presents the multireference diagnostic $Z_{s(1)}$ for all four DMRG-benchmarked compounds at their transition-state geometries. The $Z_{s(1)}$ metric, defined as the mean single-orbital entropy across the active space~\cite{Stein2016_JCTC_autosel}, provides a compact scalar measure of multiconfigurational character: values below ${\sim}0.10$ are generally considered single-reference, while values exceeding ${\sim}0.15$ indicate borderline or moderate multireference character.

All four compounds fall in the borderline regime ($Z_{s(1)} = 0.15$--$0.19$), consistent with the observation that coupled cluster captures the bulk of the correlation energy yet leaves a non-negligible residual that grows with the extent of $\pi$-delocalization. Compound~\textbf{6} exhibits the highest $Z_{s(1)}$ value ($0.189$), in line with the larger absolute CC errors reported in the main text and the extended conjugation into the chloroaryl ring. In contrast, compound~\textbf{24}, despite possessing the largest active space [84e,59o], shows a comparable $Z_{s(1)}$ value, suggesting that active-space size alone is not a reliable proxy for multireference character. These diagnostics reinforce the conclusion that the thiol--Michael addition transition states occupy a regime where single-reference methods remain qualitatively correct but where an exact active-space solver---whether classical DMRG or quantum phase estimation on FTQC hardware---can provide quantitative refinement.

\section{Solvation Model Details}
\label{sec:si_solvation}

All solvation free energies were computed using the SMD (Solvation Model based on Density) continuum solvation model~\cite{Marenich2009} as implemented in ORCA, with water as the solvent ($\epsilon = 78.39$). SMD combines a polarizable continuum with element-specific cavity surface tensions to capture both electrostatic and non-electrostatic solvation contributions.

For the charged MeS$^-$ nucleophile, the solvation free energy is particularly large ($\sim$$-$70~kcal/mol), making it the dominant solvation contribution. Errors in this term are largely systematic and cancel when computing barriers. We note that explicit microsolvation of the thiolate---e.g., by including 1--2 water molecules hydrogen-bonded to S$^-$---could improve accuracy, particularly for sterically crowded warheads where the continuum model may underestimate desolvation penalties.~\cite{Birkholz2020,AwoonorWilliams2018,Thapa2016,Roseli2023}

\section{Software Versions}
\label{sec:si_software}

\begin{table}[ht]
  \centering
  \caption{Software packages and versions used in this work.}
  \label{tab:software}
  \begin{tabular}{@{}ll@{}}
    \toprule
    Software & Version / Details \\
    \midrule
    ORCA         & 6.0.1 (DFT, CC) \\
    PySCF        & 2.10.0 (AVAS, integrals) \\
    \textsc{block2} & Latest release (DMRG solver) \\
    RDKit        & 2024.03 (molecular generation, SMILES) \\
    \bottomrule
  \end{tabular}
\end{table}

\clearpage
\bibliographystyle{apsrev4-2}
\bibliography{references}

\end{document}